\pdfoutput=1
\documentclass{article}
\usepackage[T1]{fontenc}
\usepackage{lmodern}
\usepackage[letterpaper, margin=1in]{geometry}
\usepackage{graphicx}
\usepackage[dvipsnames,svgnames]{xcolor}
\usepackage{tikz}
\usetikzlibrary{arrows.meta,calc,positioning}
\usepackage{mathtools}
\usepackage{amsmath,amssymb,amsfonts}
\usepackage{amsthm}
\usepackage{bm}

\usepackage{hyperref}
\hypersetup{
  colorlinks=true,
  linkcolor=DarkBlue,       
  citecolor=DarkRed,        
  urlcolor=DarkGreen,       
  filecolor=DarkGreen,
  pdftitle={Size-dependent hydrogen trapping in mechanism-based strain gradient plasticity: analytical and semi-analytical solutions},
  pdfauthor={Hanfeng Zhai}
}
\usepackage{array}

\usepackage[nameinlink,capitalise]{cleveref}
\crefname{equation}{Eq.}{Eqs.}
\Crefname{equation}{Eq.}{Eqs.}
\crefname{appendix}{Appendix}{Appendices}
\Crefname{appendix}{Appendix}{Appendices}
\crefname{subappendix}{Appendix}{Appendices}
\Crefname{subappendix}{Appendix}{Appendices}
\let\paperorigeqref\eqref
\renewcommand{\eqref}[1]{Eq.~\paperorigeqref{#1}}

\IfFileExists{breakcites.sty}{\usepackage{breakcites}}{}

\usepackage{enumitem}
\usepackage{multicol}
\usepackage{booktabs}
\usepackage[square,numbers,sort&compress]{natbib}
\usepackage{subcaption}
\usepackage{placeins}

\newcommand{\midgraphic}[2]{%
  \parbox[c][#1][c]{\linewidth}{\centering #2}%
}
\newsavebox{\panelrefbox}
\newsavebox{\panelrefboxii}

\crefname{lemma}{Lemma}{Lemmas}
\Crefname{lemma}{Lemma}{Lemmas}
\crefname{remark}{Remark}{Remarks}
\Crefname{remark}{Remark}{Remarks}
\crefname{proposition}{Proposition}{Propositions}
\Crefname{proposition}{Proposition}{Propositions}

\newcommand{\rd}{\text{\upshape d}}

\newcommand{\divg}{\ensuremath{\mathop{\mathrm{div}}}}
\newcommand{\grad}{\ensuremath{\mathop{\mathrm{grad}}}}
\newcommand{\sign}[1]{\mbox{sign}\ensuremath{\left(#1\right)}}

\newcommand{\bJ}{\ensuremath{\bm{J}}}                  
\newcommand{\sij}{\ensuremath{s_{ij}}}                 

\newcommand{\epse}{\ensuremath{\varepsilon_{\mathrm{e}}}}   
\newcommand{\etae}{\ensuremath{\eta}}                       
\newcommand{\sige}{\ensuremath{\sigma_{\mathrm{e}}}}        
\newcommand{\sigm}{\ensuremath{\sigma_{\mathrm{m}}}}        
\newcommand{\sigY}{\ensuremath{\sigma_{\mathrm{Y}}}}        
\newcommand{\rhoS}{\ensuremath{\rho_{\mathrm{S}}}}          
\newcommand{\rhoG}{\ensuremath{\rho_{\mathrm{G}}}}          
\newcommand{\rhoT}{\ensuremath{\rho_{\mathrm{T}}}}          
\newcommand{\cL}{\ensuremath{c_{\mathrm{L}}}}               
\newcommand{\cT}{\ensuremath{c_{\mathrm{T}}}}               
\newcommand{\thL}{\ensuremath{\theta_{\mathrm{L}}}}         
\newcommand{\thT}{\ensuremath{\theta_{\mathrm{T}}}}         
\newcommand{\NL}{\ensuremath{N_{\mathrm{L}}}}               
\newcommand{\NT}{\ensuremath{N_{\mathrm{T}}}}               
\newcommand{\WB}{\ensuremath{W_{\mathrm{B}}}}               
\newcommand{\VH}{\ensuremath{\bar{V}_{\mathrm{H}}}}         
\newcommand{\DL}{\ensuremath{D_{\mathrm{L}}}}               
\newcommand{\KT}{\ensuremath{K_{\mathrm{T}}}}               
\newcommand{\muL}{\ensuremath{\mu_{\mathrm{L}}}}            
\newcommand{\leps}{\ensuremath{l_{\varepsilon}}}            
\newcommand{\gN}{\ensuremath{\Gamma_{\mathrm{N}}}}          
\newcommand{\gT}{\ensuremath{\Gamma_{\mathrm{T}}}}          

\title{Size-dependent hydrogen trapping in mechanism-based strain gradient
plasticity: analytical and semi-analytical solutions}

\author{Hanfeng Zhai\thanks{Email: \texttt{hzhai@stanford.edu}}\\
\small Department of Mechanical Engineering, Stanford University, Stanford, CA 94305, USA}

\date{\today}

\begin{document}

\maketitle

\begin{abstract}
Hydrogen trapping at dislocation sites couples plastic hardening to interstitial storage, yet most continuum treatments of that coupling are numerical, and analytical size-dependent solutions remain scarce.
In mechanism-based strain gradient (MSG) plasticity the Taylor dislocation density $\rhoT$ measures dislocation line length per unit volume and therefore controls both the flow stress and the dislocation trap-site density through $\NT=\chi\rhoT/b$, with $b$ the Burgers vector magnitude and $\chi$ the core-site count per $b$ of dislocation line.
Combined with equilibrium lattice transport and Oriani trapping, that constitutive closure yields analytical or semi-analytical hydrogen fields for three complementary MSG problems: wire torsion isolates trap-density storage at vanishing mean stress; beam bending shows the competition between mean-stress occupancy and gradient-controlled site density; and spherical void growth localizes geometrically necessary dislocations (GNDs) into a near-surface trapping layer.
At fixed characteristic strain, pairing $\rhoG\propto 1/L$ with $\NT=\chi\rhoT/b$ gives local $1/L$ scaling of the GND trap-site density directly (for wire radius, beam thickness, or void radius $L$). Beyond that direct relation, these solutions show how local site density combines with problem-specific mean stress to control cross-sectional uptake in torsion, tensile--compressive partitioning in bending, and a size-invariant areal GND capacity in void growth.
A secondary finite-strain cavitation extension with phenomenological hydrogen-enhanced localized plasticity (HELP) softening shows that occupancy-dependent amplitude reduction can partially offset the mechanical strengthening of small voids.
These results identify when GNDs dominate dislocation trap-site capacity and distinguish occupancy-controlled from site-controlled hydrogen accumulation at micron scales.
\end{abstract}


\section{Introduction}
\label{sec:intro}

Hydrogen embrittlement of structural metals couples plastic flow, hydrostatic stress, and trapping at microstructural sites \cite{hirth1980,gangloff2003,robertson2015}.
At the micron scale the same plastic strain gradients that harden the solid also intensify dislocation storage.
Dislocation cores are principal reversible traps for hydrogen in deformed steels.
The unresolved analytical question is therefore sharp: how does the size-dependent dislocation population that raises the flow stress set the local trap-site capacity and the equilibrium hydrogen fields?

Classical continuum plasticity has no intrinsic length and predicts size-independent normalized strength once a geometry is scaled.
Experiments contradict that prediction.
Thin-wire torsion strengthens as the diameter falls from hundreds of microns to about ten microns \cite{fleck1994}; thin-foil bending and shallow indentation show the same trend with thickness or indent depth \cite{stolken1998,ma1995,mcelhaney1998,nix1998}.
Strain-gradient theories restore an intrinsic length by making the flow stress depend on both strain and strain gradient \cite{aifantis1984,fleck1993,fleck1997,gudmundson2004,gurtin2005,fleck2009}.

Mechanism-based strain gradient (MSG) plasticity starts from the Taylor dislocation model and not from a phenomenological gradient invariant \cite{taylor1938,gao1999,huang2000}.
The flow stress is set by the total dislocation density $\rhoT=\rhoS+\rhoG$ (see \cref{eq:taylor}), where $\rhoS$ is the statistically stored dislocation (SSD) density and $\rhoG$ is the geometrically necessary dislocation (GND) density.
Statistically stored dislocations accumulate through plastic deformation and represent the strain-hardening storage of the uniaxial response.
Geometrically necessary dislocations accommodate plastic strain gradients and intensify as deformation is forced into smaller volumes, thereby generating size effects \cite{nix1998}.
MSG plasticity carries a single intrinsic material length $l=3\alpha^2(\mu/\sigY)^2 b$ of order microns for typical metallic parameters (see \cref{eq:flowstress}), where $\alpha$ is the empirical Taylor coefficient, $\mu$ is the shear modulus, $\sigY$ is the uniaxial yield stress, and $b$ is the Burgers vector magnitude.
Analytical and semi-analytical mechanical solutions for torsion, bending, void growth, and cavitation serve as benchmarks \cite{huang2000}, as do related crack-tip analyses \cite{jiang2001,shi2001,hwang2003,qu2004,martinez2016ijp}.
The Taylor density measures dislocation line length per unit volume.
That geometric measure is the physical connection between plastic hardening and hydrogen trapping: the same dislocation population that hardens the solid can set the dislocation trap-site density.

Continuum descriptions of hydrogen in metals rest on lattice diffusion with trapping \cite{oriani1970,sofronis1989,krom1999}.
Lattice hydrogen moves down gradients of chemical potential and drifts up gradients of mean stress.
A second population occupies microstructural traps under Oriani equilibrium.
Dislocations affect hydrogen through both channels.
Plastic flow and strain gradients elevate local stress and bias lattice occupancy.
The same dislocations create trap sites along their cores and store trapped hydrogen even when the lattice occupancy is dilute.

Finite-element studies that combine strain-gradient plasticity with hydrogen transport report elevated mean stress near crack tips or notches and sharply increased trap-site densities in gradient zones \cite{martinez2016ijhe,martinez2016acta,isfandbod2021,fernandez2020,cupertino2022}.
Taylor-based dislocation models have already been coupled numerically to multi-trap hydrogen transport and fracture, with the dislocation population used for both hardening and trap density \cite{isfandbod2021,cupertino2022}.
Plastic strain gradients have also been identified as drivers of hydrogen transport and segregation in polycrystals \cite{yuan2022ijp}.
Coupled hydrogen diffusion and (conventional) plasticity theories continue to develop \cite{anand2011,dileo2013}, as do computational strain-gradient--diffusion models \cite{lindblom2025} and theoretical strain-gradient plasticity with species transport \cite{borokinni2024}.
Some earlier strain-gradient crack analyses evaluate elevated tip stress from gradient plasticity while still taking $\NT$ as an empirical function of plastic strain without $\rhoG$ or $l$ dependence \cite{martinez2016ijhe,martinez2016acta}.
Numerical Taylor-based multi-trap models include $\rhoS+\rhoG$ inside finite-element solvers for cracks, notches, or polycrystals \cite{isfandbod2021,cupertino2022,yuan2022ijp,lindblom2025}; in those geometries, elevated mean stress and gradient-induced trap generation occur at the same time and cannot be separated in closed form.
What those studies do not supply is an analytical or semi-analytical map from the MSG mechanical solution to equilibrium hydrogen fields and trap inventories in the classical MSG geometries, which remain purely mechanical in \cite{huang2000}.
In MSG plasticity the Taylor density already determines the effective flow stress $\sige$ (\cref{eq:flowstress}), so both SSD and GND trap capacities follow directly through the intrinsic length $l$ without a separate strain-based fit.
That link has not been fully exploited in analytical treatments of hydrogen redistribution under strain-gradient plasticity.

This paper develops that link in three parts.
First, the constitutive identity $\rhoT=\sige^2/(\sigY^2 l b)$ is established in \cref{eq:trap:rhoTfromsige}, so that the dislocation trap-site density $\NT$ follows from the MSG flow stress $\sige$ through the linear core-site closure $\NT=\chi\rhoT/b$ in \cref{eq:trapdensity}, where $\chi$ is the number of trap sites per Burgers vector length of dislocation line.
Second, that closure is combined with equilibrium hydrogen transport and Oriani trapping to obtain analytical or semi-analytical hydrogen fields for wire torsion, ultra-thin beam bending, and spherical void growth, verified independently against a two-dimensional finite-element boundary value solver.
Third, an illustrative cavitation extension admits phenomenological two-way hydrogen softening.
Across the one-way problems, combining $\rhoG=\etae/b$ (\cref{eq:taylor}, with $\etae$ the effective strain gradient of \cref{eq:invariants}) and $\NT=\chi\rhoT/b$ implies directly that the local GND trap-site density scales as $1/L$ at fixed characteristic strain, where $L$ is the wire radius, beam thickness, or void radius (\cref{eq:gnddominance,eq:disc:generic}).
Beyond that local relation, the closed-form solutions separate stress-occupancy from site-capacity effects and yield the torsional uptake factor, the bending partition ratio, and a size-invariant areal GND capacity in void growth.

\begin{figure}[htbp]
  \centering
  \includegraphics[width=0.7\textwidth]{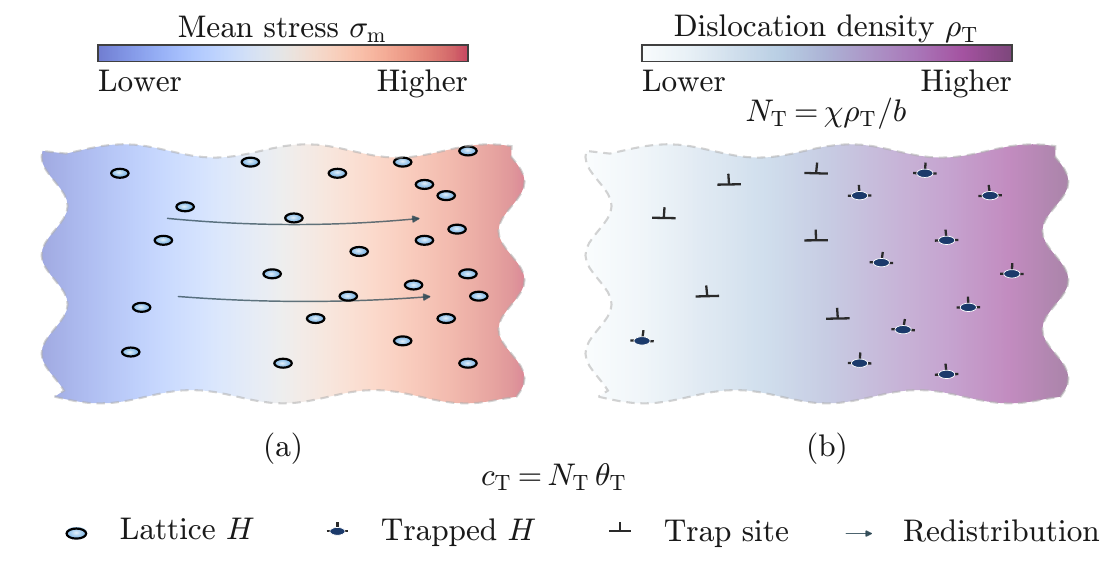}
  \caption{One-way MSG--hydrogen coupling.
    (a)~Mean stress $\sigm$ controls lattice occupancy $\thL$ and, through Oriani equilibrium, trap occupancy $\thT$.
    (b)~Total dislocation density $\rhoT$ sets the trap-site density $\NT=\chi\rhoT/b$.
    Trapped concentration follows $\cT=\NT\thT$.}
  \label{fig:mechanism}
\end{figure}

\Cref{fig:mechanism} summarizes the one-way physical picture before the constitutive development.
Two mechanical fields control trapped hydrogen, and they do so through different physical channels.
In (a), stress-assisted redistribution is driven by a spatial gradient of hydrostatic mean stress $\sigm$ (\cref{eq:meanstress}), which draws interstitial hydrogen toward regions of higher hydrostatic tension, raises the fractional lattice occupancy $\thL\in[0,1]$, and, through Oriani equilibrium (\cref{eq:oriani}), raises the fractional trap occupancy $\thT\in[0,1]$.
The arrows indicate that redistribution during equilibration; the lattice population is mobile, but its local equilibrium occupancy is set by $\sigm$.
In (b), dislocation-controlled storage is governed by the total Taylor density $\rhoT=\rhoS+\rhoG$ (\cref{eq:taylor}), which fixes the dislocation trap-site density through $\NT=\chi\rhoT/b$ (\cref{eq:trapdensity}).
Increasing $\rhoT$ (toward the right of (b)) therefore increases both empty trap sites and occupied sites, without requiring a change in mean stress.
The two channels meet in the trapped hydrogen concentration $\cT=\NT\thT$ (\cref{eq:concentrations,eq:cT}): occupancy is set by chemistry and mean stress, while site density is set by the dislocation population that also hardens the solid.
Under the one-way coupling used in \cref{sec:canonical}, mechanics determines $(\sigm,\NT)$ and hydrogen is obtained by post-processing; feedback from hydrogen-enhanced localized plasticity (HELP) softening on the flow stress is deferred to \cref{sec:cavitation}.

The three canonical problems are chosen to expose those channels separately and then together.
Wire torsion removes mean-stress drift, so spatial structure in $\cT$ comes only from $\NT$.
Beam bending activates both: antisymmetric $\sigm$ biases occupancy across the thickness, while a uniform strain gradient raises the trap-site inventory on both halves.
Spherical void growth adds localization, confining the GND contribution to $\NT$ in a near-surface shell even when the wall mean stress is comparatively low.

In the remainder of the paper, \cref{sec:theory} lays out the coupled model, \cref{sec:canonical} solves wire torsion, beam bending, and spherical void growth, \cref{sec:scaling} examines the $1/L$ scaling and possible tests, \cref{sec:cavitation} explores hydrogen-sensitive cavitation, and \cref{sec:limitations,sec:conclusion} cover assumptions and conclusions.
Mean-stress derivations and higher-order stress bounds are given in \cref{app:hydrostatic}.
The constitutive flowchart, hydrostatic finite-element verification, and qualitative non-hydrostatic void and mode-I slit demonstrations are collected in \cref{app:si:flowchart,app:si,app:si:slit}.

\section{Coupled MSG plasticity and hydrogen trapping}
\label{sec:theory}

The formulation proceeds in three steps.
MSG plasticity determines the mechanical fields and the Taylor dislocation density (\cref{sec:theory:msg}).
Equilibrium transport with Oriani trapping determines the hydrogen populations from the mean stress and the trap-site density (\cref{sec:theory:hydrogen}).
The constitutive closure then sets the trap-site density from that Taylor density (\cref{sec:theory:trap}).
\Cref{fig:mechanism} separates the two physical channels; the constitutive implementation chain is collected in \cref{app:si:flowchart}.
Two-way HELP softening is deferred to \cref{sec:cavitation}.

\subsection{MSG plasticity}
\label{sec:theory:msg}

The mechanical problem is a small-strain, deformation-theory MSG solid under proportional loading.
The sequence is kinematic: a displacement field determines the strain and strain gradient; scalar effective measures of those tensors enter the Taylor-based flow stress; the corresponding Cauchy and higher-order stresses then satisfy higher-order equilibrium.

The displacement field $u_i$ generates the strain and strain gradient \cite{fleck1997}
\begin{equation}
  \varepsilon_{ij} = \tfrac{1}{2}\left(u_{i,j} + u_{j,i}\right),
  \qquad
  \eta_{ijk} = u_{k,ij},
  \label{eq:kinematics}
\end{equation}
with $\varepsilon_{ij}=\varepsilon_{ji}$ and $\eta_{ijk}=\eta_{jik}$.
Plastic flow is taken incompressible, $\varepsilon_{kk}=0$ \cite{gao1999,huang2000}.
The effective strain $\epse$ is the von Mises measure of the strain tensor and controls SSD storage through the uniaxial hardening law.
The effective strain gradient $\etae$ is the corresponding scalar measure of $\eta_{ijk}$ and controls the GND density required by lattice curvature:
\begin{equation}
  \epse = \sqrt{\tfrac{2}{3}\,\varepsilon_{ij}\varepsilon_{ij}},
  \qquad
  \etae = \tfrac{1}{2}\sqrt{\eta_{ijk}\eta_{ijk}}.
  \label{eq:invariants}
\end{equation}
Each later problem supplies $\varepsilon_{ij}$ and $\eta_{ijk}$ from its geometry and then reduces to $\epse$ and $\etae$.

The flow stress follows from the Taylor dislocation model \cite{taylor1938,nix1998}.
The shear flow strength is $\tau_{\mathrm{f}}=\alpha\mu b\sqrt{\rhoT}$, where $\alpha\in[0.2,0.5]$ is the Taylor coefficient, $\mu$ is the shear modulus, $b$ is the Burgers vector magnitude, and $\rhoT$ is the total dislocation density (line length per unit volume).
That total density is the sum of SSD and GND densities,
\begin{equation}
  \rhoT = \rhoS + \rhoG,
  \qquad
  \rhoG = \frac{\etae}{b}.
  \label{eq:taylor}
\end{equation}
The GND density is set directly by the strain gradient.
Writing the tensile equivalent flow stress as $\sige=\sqrt{3}\,\tau_{\mathrm{f}}$ and matching the gradient-free uniaxial response $\sige=\sigY f(\epse)$ gives the MSG flow stress and its intrinsic length,
\begin{equation}
  \sige = \sigY \sqrt{f^2(\epse) + l\,\etae},
  \qquad
  l = 3\alpha^2 \left(\frac{\mu}{\sigY}\right)^2 b,
  \qquad
  f(\epse) = \left(\frac{E\,\epse}{\sigY}\right)^{N},
  \label{eq:flowstress}
\end{equation}
with yield stress $\sigY$, Young's modulus $E$, and hardening exponent $0\le N<1$.
The intrinsic length $l$ is the material length at which the GND contribution $l\etae$ becomes comparable to the SSD contribution $f^2(\epse)$ for strain gradients of order the characteristic strain itself; for metallic parameters it is of order microns.
The hardening function $f(\epse)$ is the normalized uniaxial flow curve in the absence of strain gradients: it encodes power-law strain hardening of the SSD population and reduces to the elastic slope only in the cavitation extension below.
The corresponding Cauchy stress is determined up to a hydrostatic part by the flow direction.
Its deviatoric part is denoted $\sij$ \cite{gao1999},
\begin{equation}
  \sij = \frac{2\,\varepsilon_{ij}}{3\,\epse}\,\sige.
  \label{eq:sigdev}
\end{equation}

Equilibrium follows from the virtual-work statement of Fleck and Hutchinson, with work conjugates $\sigma_{ij}$ and the higher-order stress $\tau_{ijk}=\tau_{jik}$ \cite{fleck1997,huang2000}:
\begin{equation}
  s_{ik,i} - \tau'_{ijk,ij} + H_{,k} + f_k = 0,
  \qquad
  H = \tfrac{1}{3}\sigma_{kk} - \tfrac{1}{2}\tau_{jkk,j},
  \label{eq:equilibrium}
\end{equation}
where $\tau'_{ijk}$ is the deviatoric higher-order stress and $f_k$ is a body force.
The higher-order stress is the energetic conjugate of the strain gradient.
It enters the traction boundary conditions on surfaces where higher-order tractions are prescribed.
Its magnitude scales with $\leps^2$, where $\leps=\beta(\mu/\sigY)b$ with $\beta\in[1,10]$ is a mesoscale cell size; the full form of $\tau'_{ijk}$ is recorded in \cref{app:hydrostatic}.

The canonical solutions of \cref{sec:canonical} inherit the kinematic fields of Huang et al.~\cite{huang2000}.
Lateral surfaces and the void wall are treated as traction-free under the lower-order MSG/CMSG closure used for mean stress, consistent with $\sigm\approx H$.
Higher-order tractions conjugate to $\tau_{ijk}$ are treated as in that reference and are not re-derived here.

Mean stress is defined as the hydrostatic part of the Cauchy stress,
\begin{equation}
  \sigm = \tfrac{1}{3}\sigma_{kk} = H + \tfrac{1}{2}\tau_{jkk,j} \approx H .
  \label{eq:meanstress}
\end{equation}
All hydrogen calculations use the leading-order lower-order MSG/CMSG pressure $\sigm\approx H$, the same working closure as Huang et al.~\cite{huang2000,huang2004}.
Dropping $\tau_{ijk}$ in \cref{eq:equilibrium} and setting $\sigm=H$ reduces the stress balance $s_{ik,i}+\sigma_{\mathrm{m},k}+f_k=0$ and the traction-free boundary conditions directly to the deformation-theory form of conventional mechanism-based strain gradient (CMSG) plasticity \cite{huang2004} outside unresolved boundary layers of thickness $\mathcal{O}(\leps)$.
The higher-order balance \cref{eq:equilibrium} is retained here and in \cref{app:hydrostatic} to bound the omitted $\mathcal{O}(\leps^2)$ stress terms against \cite{huang2000} and mark the $\lvert x_2\rvert\lesssim\leps$ neutral-axis layer in rigid-plastic beam bending where $\sigm^{\mathrm{out}}$ is discontinuous.
Appendix~A specifies the deviatoric higher-order stress $\tau'_{ijk}$ and does not determine the contracted full stress $\tau_{jkk,j}$; adopting the CMSG lower-order closure avoids that constitutive ambiguity while keeping the deviatoric response and flow stress \cref{eq:flowstress} exact.
Because lattice hydrogen depends exponentially on $\sigm$ through $\exp[\sigm\VH/(RT)]$ in \cref{eq:boltzmann} below, a mean-stress difference $\Delta\sigm$ perturbs $\cL$ by $\exp(\varsigma\,\Delta\sigm/\sigY)-1$ and trap occupancy $\thT$ by approximately $(1-\thT)\varsigma\,\Delta\sigm/\sigY$, where $\varsigma=\sigY\VH/(RT)=0.32$ (\cref{tab:params}).
Evaluating the retained $\mathcal{O}(\leps^2)$ void integral in \cref{eq:app:huang44} shows that for $\beta=1$ ($\leps/l\approx 0.01$) the resulting shift in $\cL$ stays below $0.6\%$ across $l/R_0\le 10$ ($\leps/R_0\lesssim 0.10$); once structural size approaches $\leps$ ($\leps/L\gtrsim 0.3$, inside $\lvert x_2\rvert\lesssim\leps$ at the bending neutral axis, or within $\mathcal{O}(\leps)$ of a sharp crack tip \cite{shi2001,qu2004}), higher-order stress effects become noticeable and continuum MSG approaches its mesoscale resolution limit \cite{huang2000,huang2004}.
Mean stress drives hydrogen transport in the equilibrium theory below.

\subsection{Equilibrium hydrogen transport and Oriani trapping}
\label{sec:theory:hydrogen}

Hydrogen occupies normal interstitial lattice sites and reversible dislocation traps.
Let $\NL$ and $\NT$ be the lattice- and trap-site densities, and let $\thL,\thT\in[0,1]$ be the corresponding occupancies.
The lattice and trapped concentrations are then
\begin{equation}
  \cL = \thL \NL,
  \qquad
  \cT = \thT \NT.
  \label{eq:concentrations}
\end{equation}
The lattice chemical potential in a stressed solid is \cite{sofronis1989,dileo2013}
\begin{equation}
  \muL = \mu^0 + R T \ln\!\frac{\thL}{1-\thL} - \VH\,\sigm,
  \label{eq:muL}
\end{equation}
with gas constant $R$, absolute temperature $T$, partial molar volume $\VH$, and reference potential $\mu^0$.
Writing the mechanical work term in \cref{eq:muL} solely as $-\VH\sigm$ assumes that dissolved hydrogen induces only an isotropic dilatational distortion of the host lattice with constant partial molar volume $\VH$ \cite{sofronis1989,dileo2013}.
Other chemo-elastic couplings, notably the modulus effect arising from hydrogen-induced changes of the host alloy elastic constants $(E,\mu)$ as well as non-spherical lattice distortions \cite{hirth1980,sofronis1989}, may also play a role depending on the host material and are omitted here.
The governing transport equation is the hydrogen mass balance.
Only lattice hydrogen diffuses \cite{sofronis1989,krom1999}:
\begin{equation}
  \frac{\partial}{\partial t}\left(\cL + \cT\right) + \divg \bJ = 0,
  \qquad
  \bJ = -\frac{\DL\, \cL}{R T}\,\grad \muL,
  \label{eq:massbalance}
\end{equation}
with lattice diffusivity $\DL$.
Lattice and trapped populations are tied by Oriani equilibrium \cite{oriani1970},
\begin{equation}
  \frac{\thT}{1-\thT} = \KT\,\frac{\thL}{1-\thL},
  \qquad
  \KT = \exp\!\left(\frac{\WB}{R T}\right),
  \label{eq:oriani}
\end{equation}
with binding energy $\WB>0$, typically $20$--$60$\,kJ/mol for dislocation traps in iron \cite{kumnick1980,hirth1980}.

The analysis is restricted to equilibrium transport.
The load is held for a time much longer than the lattice diffusion time scale $L^{2}/\DL$, where $L$ is the characteristic structural length, so the lattice flux vanishes, $\bJ=\bm{0}$, and $\muL$ becomes uniform.
Reversible trapping can retard the effective transport and lengthen the true hold time relative to that lattice estimate.
The imposed boundary condition is a hydrogen reservoir at fixed lattice chemical potential.
A reference state is defined at the stress-free reservoir, with lattice occupancy $\thL^0$ and lattice concentration $\cL^0=\thL^0\NL$.
Equating $\muL$ throughout the body to that reservoir value makes the body an open system at fixed chemical potential: total hydrogen content adjusts to the stress field.
A closed system at fixed total hydrogen would instead shift $\muL$ as stress redistributes the interstitial population; the equilibrium results below use the fixed-potential condition.

Uniform $\muL$ in \cref{eq:muL} gives the stress-dependent lattice concentration
\begin{equation}
  \frac{\thL}{1-\thL}
  = \frac{\thL^0}{1-\thL^0}
    \exp\!\left(\frac{(\sigm - \sigm^0)\,\VH}{R T}\right)
  \quad \xRightarrow{\;\thL \ll 1\;} \quad
  \cL = \cL^0 \exp\!\left(\frac{(\sigm - \sigm^0)\,\VH}{R T}\right),
  \label{eq:boltzmann}
\end{equation}
where $\sigm^0$ is the reference mean stress.
The trapped concentration then follows from \cref{eq:oriani}:
\begin{equation}
  \cT = \NT\,\thT,
  \qquad
  \thT = \frac{\KT \thL}{1 - \thL + \KT \thL}.
  \label{eq:cT}
\end{equation}
The reservoir reference occupancy
\begin{equation}
  \thT^{0}
  = \frac{\KT\thL^{0}}{1-\thL^{0}+\KT\thL^{0}}
  \label{eq:thT0}
\end{equation}
is used to normalize trapped fields in the figures.
Lattice concentration responds only to $\sigm$ through \cref{eq:boltzmann}.
Trapped concentration responds to both the lattice occupancy $\thL$ and the trap-site density $\NT$.
The MSG/Taylor dislocation density enters the constitutive closure for that trap-site density, as made explicit next.

\subsection{Dislocation-based trap density}
\label{sec:theory:trap}

Starting from the Taylor shear strength and the MSG flow stress \cite{taylor1938,nix1998,gao1999,huang2000},
\begin{equation}
  \tau_{\mathrm{f}} = \alpha \mu b \sqrt{\rhoT},
  \qquad
  \sige = \sigY \sqrt{f^2(\epse) + l\,\etae},
  \qquad
  l = 3\alpha^2 \left(\frac{\mu}{\sigY}\right)^2 b,
  \label{eq:trap:start}
\end{equation}
the tensile equivalent $\sige=\sqrt{3}\,\tau_{\mathrm{f}}$ inverts to
\begin{equation}
  \rhoT = \frac{\sige^2}{3\alpha^2\mu^2 b^2}.
  \label{eq:trap:taylorinvert}
\end{equation}
The definition of $l$ rearranges to $3\alpha^2\mu^2 b^2 = l b\,\sigY^2$, so
\begin{equation}
  \rhoT = \frac{\sige^2}{\sigY^2\,l\,b}
  = \frac{f^2(\epse) + l\,\etae}{l\,b}
  = \rhoS + \rhoG,
  \label{eq:trap:rhoTfromsige}
\end{equation}
with the SSD and GND parts
\begin{equation}
  \rhoS = \frac{f^2(\epse)}{l\,b},
  \qquad
  \rhoG = \frac{\etae}{b}.
  \label{eq:trap:split}
\end{equation}
Dislocation cores supply the reversible trap sites of interest here \cite{kumnick1980,taha2001,krom1999}.
The Taylor density $\rhoT$ is an effective forest-dislocation density that sets the flow stress.
It is not automatically identical to the complete geometric line density available for trapping.
With $\chi$ trap sites per Burgers vector magnitude of line, the constitutive closure
\begin{equation}
  \NT = \chi\,\frac{\rhoT}{b}
  = \frac{\chi}{l\,b^2}\,\frac{\sige^2}{\sigY^2}
  \label{eq:trapdensity}
\end{equation}
converts that Taylor density into a dislocation trap-site density.
To estimate when geometrically necessary dislocations dominate the trap inventory in a structure of characteristic dimension $L$ deformed to a characteristic macroscopic strain $\varepsilon^\ast$ (specifically surface shear strain $\Gamma=\kappa a$ with $L=a$ in wire torsion, axial surface strain $\varepsilon_s=\kappa h/2$ with $L=h$ in beam bending, and normalized wall expansion $\delta=u_0/R_0$ with $L=R_0$ in spherical void growth; see \cref{sec:scaling:generic}), dimensional scaling gives $\etae\sim\varepsilon^\ast/L$ and $\epse\sim\varepsilon^\ast$.
GND-dominated trapping ($\rhoG/\rhoT\gtrsim\tfrac12$) then holds when
\begin{equation}
  L \lesssim \frac{l\,\varepsilon^\ast}{f^2(\varepsilon^\ast)}.
  \label{eq:gnddominance}
\end{equation}

The SSD term is the density required by the gradient-free uniaxial law $\sige=\sigY f(\epse)$.
The GND term is the density required by the plastic strain gradient.
Because both contributions enter $\rhoT$, and because $\NT$ is taken proportional to $\rhoT$, the same density that raises the flow stress is used to create trap sites.
The closure does not imply that $\sige$ sets the chemical potential, the trap occupancy, or the lattice concentration.
Those quantities follow from $\muL$, $\sigm$, and $\WB$.
\Cref{eq:boltzmann,eq:cT,eq:trapdensity} are therefore one-way: mechanics drives hydrogen.
A phenomenological gradient theory that hardens through an invariant of $\eta_{ijk}$ without identifying the hardening agent with dislocation density does not yield \cref{eq:trapdensity} unless an independent $\NT$ law is supplied.

\subsection{Dimensionless parameters and assumptions}
\label{sec:theory:params}

Three dimensionless groups organize the hydrogen and size dependence,
\begin{equation}
  \varsigma = \frac{\sigY \VH}{R T},
  \qquad
  \KT \thL^0
  \quad(\thL^0\ll 1),
  \qquad
  \frac{l}{L},
  \label{eq:groups}
\end{equation}
namely the stress-drift strength, the dilute-limit reference trap-occupancy product, and the ratio of intrinsic length to characteristic structural length $L\in\{a,h,R_0\}$.
The full response also depends on the mechanical ratios $N$, $E/\sigY$, $\alpha$, $\beta$, and, when HELP softening is admitted, on $\xi$.

The parameters in \cref{tab:params} are a prototype bcc reference, not a calibrated alloy fit.
The mechanical constants follow the MSG study of Huang et al.~\cite{huang2000}.
The hydrogen data are representative of room-temperature iron and mild steels \cite{sofronis1989,krom1999,kumnick1980,taha2001}; the intended physical range is ferritic or martensitic bcc iron alloys in which dislocation cores dominate reversible trapping.
One trap per atomic plane is conventionally written $N_{\mathrm{T}}=\sqrt{2}\rho/a_0$ \cite{taha2001}; for bcc $b=\sqrt{3}\,a_0/2$ that corresponds to $\chi=\sqrt{3/2}\approx 1.225$.
The value $\chi=1$ in \cref{tab:params} is an order-one prototype, not that conventional count.
Under uniform plastic deformation ($\etae=0$) with \cref{tab:params}, plastic strains $\epse\in[0.05,0.40]$ yield $\rhoS\in[3.0,6.9]\times 10^{15}$\,m$^{-2}$ and $N_{\mathrm{T}}^{\mathrm{SSD}}=\chi f^2(\epse)/(l b^2)\in[1.2,2.8]\times 10^{25}$\,m$^{-3}$, consistent with geometric core-site counts $\NT\sim 10^{24}$--$10^{25}$\,m$^{-3}$ used for reversible core traps ($\WB\approx 20$--$30$\,kJ/mol) in cold-worked ferritic steels \cite{hirth1980,taha2001}.
Separate permeation measurements on annealed zone-refined iron by Kumnick and Johnson \cite{kumnick1980} (fitted in \cite{sofronis1989,krom1999}) probe sparser, deeper deformation traps ($\WB\approx 59.9$\,kJ/mol, $\NT\approx 10^{21}$--$2\times 10^{23}$\,m$^{-3}$, corresponding to an effective $\chi_{\mathrm{eff}}\sim 10^{-2}$).
Because $\chi$ enters \cref{eq:trapdensity} as a constant prefactor, $\chi$ drops out of all normalized profiles $\cT/[\chi\thT^{0}/(l b^2)]$, the torsional enhancement factor $Q(a)$, and the bending ratio $\bar c_{\mathrm{T}}/\bar c_{\mathrm{T}}^{\mathrm{thick}}$.
The reference set gives $\varsigma=0.32$, $\KT=1.7\times10^{5}$, and $l=4.8\,\mu$m.
The figures use $\beta=1$, the least conservative admissible cell-size coefficient in the usual MSG range $\beta\in[1,10]$, hence $\leps=0.05\,\mu$m.
These values are used throughout the paper without restatement.

\begin{table}[htbp]
  \centering
  \caption{Prototype bcc reference parameters.
    Mechanical constants follow \cite{huang2000}.
    Hydrogen data are of the order reported for iron at $T=300$\,K \cite{sofronis1989,krom1999,kumnick1980,taha2001}.}
  \label{tab:params}
  \begin{tabular}{llll}
    \toprule
    Parameter & Symbol & Value & Notes \\
    \midrule
    Yield stress & $\sigY$ & $400$\,MPa & \\
    Shear modulus & $\mu$ & $200\,\sigY = 80$\,GPa & \cite{huang2000} \\
    Young's modulus & $E$ & $500\,\sigY = 200$\,GPa & \cite{huang2000} \\
    Hardening exponent & $N$ & $0.2$ & \cite{huang2000} \\
    Taylor coefficient & $\alpha$ & $0.4$ & \cite{huang2000} \\
    Burgers vector magnitude & $b$ & $0.25$\,nm & \\
    Cell-size coefficient & $\beta$ & $1$ & \cite{huang2000} \\
    Mesoscale cell size & $\leps$ & $\beta(\mu/\sigY)b=0.05\,\mu$m
      & \cref{eq:app:tau} \\
    Intrinsic length & $l$ & $3\alpha^2(\mu/\sigY)^2 b = 4.8\,\mu$m
      & \cref{eq:flowstress} \\
    Interstitial lattice site density & $\NL$ & $5.1\times10^{29}$\,m$^{-3}$
      & bcc, $6$ sites/atom \cite{krom1999} \\
    Partial molar volume & $\VH$ & $2.0\times10^{-6}$\,m$^{3}$/mol
      & \cite{sofronis1989} \\
    Trap binding energy & $\WB$ & $30$\,kJ/mol
      & reversible core trap \cite{hirth1980} \\
    Trap sites per $b$ of line & $\chi$ & $1$ & order-one prototype \\
    Reference lattice occupancy & $\thL^0$ & $1\times10^{-6}$
      & $\cL^0 = 5.1\times10^{23}$\,m$^{-3}$ \\
    Temperature & $T$ & $300$\,K & \\
    \bottomrule
  \end{tabular}
\end{table}

\FloatBarrier

\section{Canonical solutions}
\label{sec:canonical}

The closure \cref{eq:trapdensity} is applied under one-way coupling to three MSG problems.
Torsion and the outer bending fields are analytical.
The spherical-void mean stress and remote tension are definite integrals of $\sige$ and are evaluated by quadrature.
Mean-stress expressions use the leading-order lower-order MSG/CMSG closure $\sigm\approx H$ \cite{huang2000,huang2004}.
The outer bending field is unused within an $\mathcal{O}(\leps)$ band about the neutral axis.

\subsection{Wire torsion}
\label{sec:torsion}

\begin{figure}[htbp]
  \centering
  \includegraphics[width=0.16\textwidth]{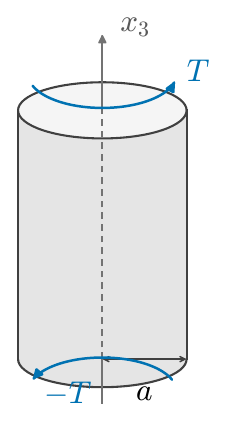}
  \caption{Wire of radius $a$ under equal-and-opposite end torques $\pm T$.
    The surface strain is $\Gamma=\kappa a$; with $\sigm\approx 0$, lattice concentration remains uniform.}
  \label{fig:torsion:a}
\end{figure}

Torsion removes mean-stress-driven hydrogen transport and therefore isolates trap-density-controlled storage.
A circular wire of radius $a$ is twisted monotonically to a twist per unit length $\kappa$ under deformation theory (\cref{fig:torsion:a}).
Equal-and-opposite end torques $\pm T$ impose the twist; the lateral surface is traction-free; comparisons below are made at fixed surface shear strain $\Gamma=\kappa a$.
The loading is proportional.
To the working outer approximation the mean stress vanishes, so every spatial feature of the hydrogen field is attributable to the trap-site density of \cref{eq:trapdensity}.

With $u_1=-\kappa x_2 x_3$, $u_2=\kappa x_1 x_3$, $u_3=0$, the non-vanishing components are \cite{huang2000}
\begin{equation}
  \varepsilon_{13} = \varepsilon_{31} = -\frac{\kappa}{2} x_2,
  \qquad
  \varepsilon_{23} = \varepsilon_{32} = \frac{\kappa}{2} x_1,
  \qquad
  \eta_{231} = \eta_{321} = -\kappa,
  \qquad
  \eta_{132} = \eta_{312} = \kappa.
  \label{eq:torsion:kinematics}
\end{equation}
The effective strain grows linearly with radius while the effective strain gradient is uniform,
\begin{equation}
  \epse = \frac{\kappa r}{\sqrt{3}},
  \qquad
  \etae = \kappa,
  \label{eq:torsion:invariants}
\end{equation}
so the flow stress is
\begin{equation}
  \sige(r) = \sigY\sqrt{f^2\!\left(\frac{\kappa r}{\sqrt{3}}\right)+ l\,\kappa}.
  \label{eq:torsion:flowstress}
\end{equation}
The stress state is pure shear.
Equilibrium with the traction-free lateral surface forces $H=0$ throughout the cross-section (\cref{app:hydrostatic}).
Higher-order contributions proportional to $\leps^2$ are neglected; their relative stress magnitude is of order $(\leps/a)^2$.
The mean stress therefore vanishes to the working approximation,
\begin{equation}
  \sigm \approx 0.
  \label{eq:torsion:sigm}
\end{equation}
With $\sigm=0$ everywhere, \cref{eq:boltzmann} gives a uniform lattice concentration and a uniform trap occupancy,
\begin{equation}
  \cL(r) = \cL^0,
  \qquad
  \thL(r) = \thL^0,
  \qquad
  \thT = \frac{\KT\thL^0}{1 - \thL^0 + \KT\thL^0}.
  \label{eq:torsion:cL}
\end{equation}
The trapped concentration follows from \cref{eq:trapdensity} and separates into SSD and GND parts,
\begin{equation}
  \cT(r) = \frac{\chi\,\thT}{l\,b^2}
  \left[\,f^2\!\left(\frac{\kappa r}{\sqrt{3}}\right) + l\,\kappa\,\right]
  = \underbrace{\frac{\chi\,\thT}{l\,b^2}\,
  \left(\frac{E\kappa r}{\sqrt{3}\,\sigY}\right)^{2N}}_{\text{SSD}}
  + \;\underbrace{\chi\,\thT\,\frac{\kappa}{b^{2}}}_{\text{GND}}.
  \label{eq:torsion:cT}
\end{equation}
The SSD part inherits the $r^{2N}$ radial dependence of the power-law hardening $f(\epse)=(E\epse/\sigY)^N$ and peaks at the surface; the exponent $N$ therefore controls how strongly SSD trapping concentrates near $r=a$.
The GND part is uniform because the strain gradient of torsion is uniform: every material point accommodates the same lattice curvature $\kappa$, so $\rhoG=\kappa/b$ is independent of radius.

Averaging \cref{eq:torsion:cT} over the cross-section at fixed surface strain $\Gamma=\kappa a$ gives
\begin{equation}
  \bar{\cT}
  = \frac{\chi\,\thT}{l\,b^2}
  \left[\frac{f^2(\Gamma/\sqrt{3})}{N+1} + \frac{l\,\Gamma}{a}\right],
  \label{eq:torsion:uptake}
\end{equation}
since $\kappa=\Gamma/a$ maps the uniform GND term to $l\Gamma/a$.
The enhancement over the SSD-only (gradient-free) reference is
\begin{equation}
  Q(a) = 1 + (N+1)\,\frac{l\,\Gamma}
  {a\,f^2\!\left(\Gamma/\sqrt{3}\right)}.
  \label{eq:torsion:Q}
\end{equation}
Here the comparator retains the conversion scale $l$ in $N_{\mathrm{T}}^{\mathrm{SSD}}=\chi f^{2}/(l b^{2})$ and suppresses only the $l\eta$ term; it is not the literal limit $l=0$, which would make \cref{eq:trapdensity} undefined.
At fixed $\Gamma$, thinner wires require larger twist, $\kappa=\Gamma/a$, and the GND density $\kappa/b$ grows in proportion.
The SSD term depends only on $\Gamma$ and is size independent.
For the parameters of \cref{tab:params} and $\Gamma=0.1$, $Q=1.15$ at $a=1\,\mu$m and $Q=2.5$ at $a=0.1\,\mu$m.
Because $Q-1\propto\Gamma^{1-2N}$, the enhancement increases with strain for $N<1/2$, is strain independent for $N=1/2$, and decreases with strain for $N>1/2$; for $N=0.2$ the size effect on hydrogen uptake is strongest at small radius.

The trapped inventory per unit volume is proportional to $\rhoT$, the line length stored per unit volume.
Twisting a thin wire and a thick wire to the same surface strain produces the same SSD line length.
The thin wire must store more GND line length because the imposed lattice curvature $\kappa=\Gamma/a$ is larger.
The extra line length carries extra core sites, each filled to the same trap occupancy $\thT$ because the chemical driving force is uniform.
Hydrogen uptake in torsion is therefore a geometrically controlled measure of the GND population.

Two features of \cref{eq:torsion:cT} deserve qualification.
First, the SSD contribution vanishes at the wire axis because the power law gives $f(0)=0$; that zero is a property of the chosen constitutive law, not a statement about real materials.
Second, an undeformed metal may contain a size-independent background density of reversible traps $\NT^{0}$ of comparable binding energy (for example an annealed initial dislocation density $\rho_0$ contributing $\chi\rho_0/b$, plus baseline microstructural traps).
Defining the dimensionless pre-existing trap ratio $\delta_0\equiv \NT^{0}/[\chi/(l b^2)]=\rho_0^{\mathrm{eff}} l b$ adds $\delta_0$ inside the bracket of \cref{eq:torsion:uptake}, so the enhancement relative to the thick-wire ($a\to\infty$) reference generalizes to
\begin{equation}
  Q(a;\delta_0) \equiv \frac{\bar{\cT}(a)}{\bar{\cT}(\infty)}
  = 1 + \frac{l\,\Gamma/a}{\delta_0 + \dfrac{f^2(\Gamma/\sqrt{3})}{N+1}}
  = 1 + \frac{Q(a;0) - 1}{1 + \dfrac{(N+1)\,\delta_0}{f^2(\Gamma/\sqrt{3})}}.
  \label{eq:torsion:Q_init}
\end{equation}
Pre-existing traps preserve the $1/a$ scaling, attenuate $Q-1$ by a radius-independent factor, and regularize the $\Gamma\to 0$ limit so that $Q(a;\delta_0)-1\to l\Gamma/(a\delta_0)\to 0$ even when $N>1/2$.
For \cref{tab:params} ($1/(l b) =$ $8.33\times 10^{14}$\,m$^{-2}$ and $f^2(\Gamma/\sqrt{3})/(N+1)=3.20$ at $\Gamma=0.1$), an annealed initial density $\rho_0=10^{12}$\,m$^{-2}$ ($\delta_0=1.2\times 10^{-3}$) changes $Q$ by less than $0.04\%$ across all radii, and even a heavy baseline $\rho_0^{\mathrm{eff}}=10^{14}$\,m$^{-2}$ ($\delta_0=0.12$) shifts $Q$ at $a=0.2\,\mu$m only from $1.750$ to $1.723$ (a separate saturated deep-trap population shifts $\bar{\cT}(\infty)$ analogously).
In dimensional form $\bar{\cT}(a)-\bar{\cT}(\infty)=\chi\thT\Gamma/(b^2 a)$, so $\NT^{0}$ cancels out of the linear $1/a$ slope; the baseline-free closed forms below therefore set $\delta_0=0$.

The structure of \cref{eq:torsion:uptake} suggests a possible experimental test.
Because $\sigm\equiv0$, a desorption measurement on charged wires twisted to the same surface strain would probe the trap inventory without stress-field deconvolution: plotting the volume-normalized trapped concentration against $1/a$ would, if the traps survive unloading, give a measurable linear contribution whose slope isolates the predicted GND term $\chi\thT\Gamma/b^{2}$.
The paper proposes that test; it does not validate it.
The measurement also requires that surface entry effects be size independent.

\begin{figure}[!htbp]
  \centering
  \sbox{\panelrefbox}{\includegraphics[width=0.36\textwidth]{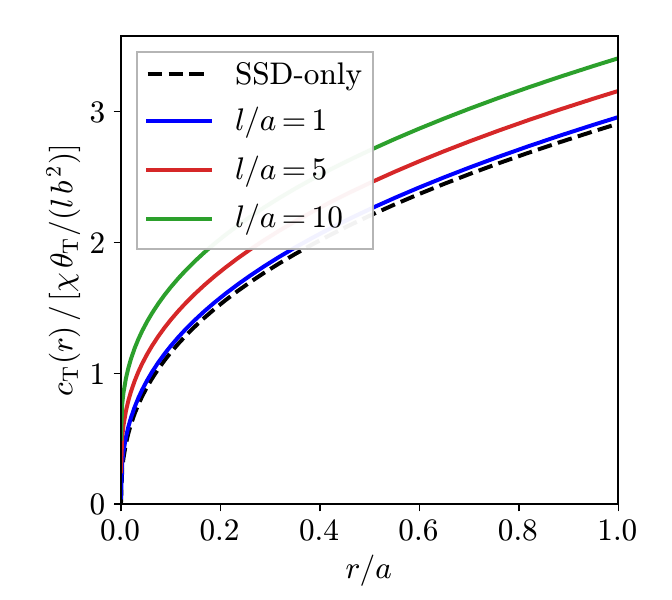}}
  \begin{subfigure}[b]{0.36\textwidth}
    \centering
    \midgraphic{\ht\panelrefbox}{\includegraphics[width=\linewidth]{figures/fig3b.pdf}}
    \caption{}
    \label{fig:torsion:results:a}
  \end{subfigure}\hspace{1.5em}
  \begin{subfigure}[b]{0.36\textwidth}
    \centering
    \midgraphic{\ht\panelrefbox}{\includegraphics[width=\linewidth]{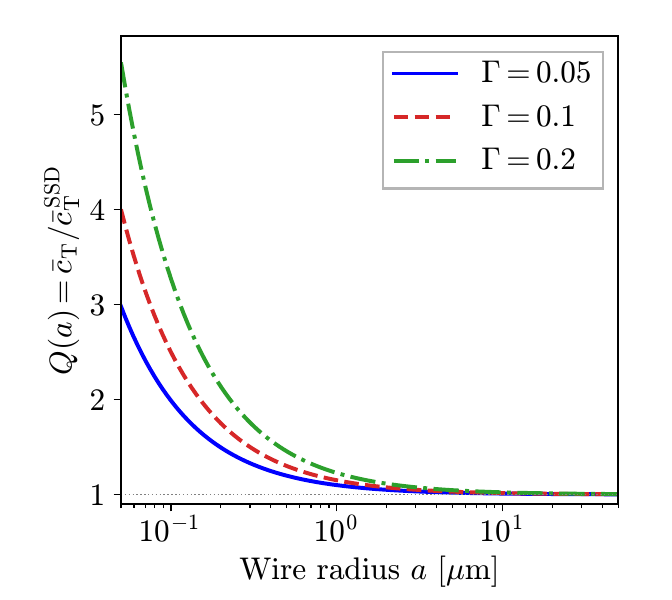}}
    \caption{}
    \label{fig:torsion:results:b}
  \end{subfigure}
  \caption{Wire torsion ($l=4.8\,\mu$m; trapped fields normalized by $\chi\thT/(l b^{2})$).
    (a)~Radial trapped concentration $\cT(r)$ at $\Gamma=0.05$: an $r^{2N}$ SSD part plus a uniform GND floor that remains finite at the axis.
    (b)~Enhancement $Q=\bar{c}_{\mathrm{T}}/\bar{c}_{\mathrm{T}}^{\mathrm{SSD}}$ versus wire radius for $\Gamma=0.05$, $0.1$, and $0.2$; the GND contribution to that enhancement grows as $1/a$.}
  \label{fig:torsion:results}
\end{figure}

In \cref{fig:torsion:results:a}, increasing $l/a$ adds a uniform GND offset to the $r^{2N}$ SSD profile; the separation is largest near the axis, where the idealized SSD density vanishes because $f(0)=0$.
The MSG correction supplies a radius-independent floor set by the lattice curvature $\kappa=\Gamma/a$: every material point must accommodate the same bend of the crystal, so $\rhoG=\kappa/b$ and the corresponding GND trap contribution do not vanish at $r=0$.
\Cref{fig:torsion:results:b} integrates that radial pattern into $Q$.
At large $a$ the GND term $l\Gamma/a$ is small compared with the surface SSD contribution, so $Q\to1$.
As $a$ falls toward $l$, the same surface strain requires a larger twist per unit length and therefore a larger uniform GND population per unit volume; $Q$ rises approximately as $1/a$.
For $N=0.2$, \cref{eq:torsion:Q} gives $Q-1\propto\Gamma^{0.6}/a$, separating a size-independent SSD baseline from a GND-controlled regime without invoking mean-stress transport.

\subsection{Beam bending}
\label{sec:bending}

\begin{figure}[htbp]
  \centering
  \includegraphics[width=0.35\textwidth]{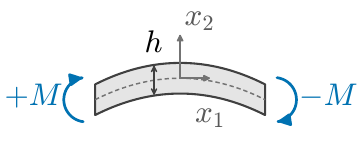}
  \caption{Plane-strain beam of thickness $h$ under equal-and-opposite end couples $\pm M$, bent to surface strain $\varepsilon_s=\kappa h/2$.}
  \label{fig:bending:a}
\end{figure}

Bending couples the two hydrogen mechanisms that torsion separates.
An ultra-thin beam of thickness $h$ is bent in plane strain to curvature $\kappa$ under deformation theory (\cref{fig:bending:a}).
Equal-and-opposite end couples $\pm M$ impose the curvature; the faces $x_2=\pm h/2$ are traction-free; all fields depend only on $x_2$; comparisons are made at fixed surface strain $\varepsilon_s=\kappa h/2$.
A uniform strain gradient elevates the trap-site density everywhere, while antisymmetric mean stress partitions lattice hydrogen to the tensile side.

Before writing the outer mean-stress field, the higher-order approximation must be stated.
The outer solution uses the working closure $\sigm\approx H$.
That outer field is discontinuous at $x_2=0$ and is used only for $\lvert x_2\rvert\gg\leps$, that is, over most of the thickness when $\leps\ll h$.
A globally continuous $\sigm$ would require a matched inner construction or a full higher-order MSG computation; neither is carried out here.

The kinematics are \cite{huang2000}
\begin{equation}
  \varepsilon_{11} = -\varepsilon_{22} = \kappa x_2,
  \qquad
  \eta_{112} = \eta_{222} = -\kappa,
  \qquad
  \eta_{121} = \eta_{211} = \kappa,
  \label{eq:bending:kinematics}
\end{equation}
so the effective measures and the flow stress are
\begin{equation}
  \epse = \frac{2\kappa\,\lvert x_2\rvert}{\sqrt{3}},
  \qquad
  \etae = \kappa,
  \qquad
  \sige(x_2) = \sigY\sqrt{f^2\!\left(\frac{2\kappa\lvert x_2\rvert}{\sqrt{3}}\right)+ l\,\kappa}.
  \label{eq:bending:invariants}
\end{equation}
The strain is odd in $x_2$, while the strain gradient is uniform, as in torsion.
The corresponding deviatoric stress from \cref{eq:sigdev} is
\begin{equation}
  s_{11} = -s_{22} = \sign{x_2}\,\frac{\sige}{\sqrt{3}}.
  \label{eq:bending:sigdev}
\end{equation}
Equilibrium with traction-free faces then determines the outer mean stress (\cref{app:hydrostatic}),
\begin{equation}
  \sigm^{\mathrm{out}}(x_2) = \sign{x_2}\,\frac{\sige(x_2)}{\sqrt{3}},
  \qquad
  \lvert x_2\rvert \gg \leps,
  \label{eq:bending:sigm}
\end{equation}
which is antisymmetric and equals $\pm\sige/\sqrt{3}$ on the tensile and compressive sides.
Approaching the neutral axis from either side gives the outer limits
\begin{equation}
  \sigm^{\mathrm{out}}(0^{\pm}) = \pm\,\frac{\sigY}{\sqrt{3}}\sqrt{l\,\kappa}.
  \label{eq:bending:jump}
\end{equation}
Those finite one-sided limits are a property of the outer solution only.
The outer hydrogen fields are unused for $\lvert x_2\rvert\lesssim\leps$.

With a zero-stress reference and the outer mean stress, the lattice concentration is
\begin{equation}
  \cL(x_2) = \cL^0 \exp\!\left(
  \sign{x_2}\,\frac{\varsigma}{\sqrt{3}}\,
  \sqrt{f^2\!\left(\tfrac{2\kappa\lvert x_2\rvert}{\sqrt{3}}\right)
  + l\kappa}\,\right),
  \qquad
  \lvert x_2\rvert \gg \leps.
  \label{eq:bending:cL}
\end{equation}
The surface partition ratio
\begin{equation}
  \frac{\cL(h/2)}{\cL(-h/2)}
  = \exp\!\left(\frac{2\varsigma}{\sqrt{3}}
  \sqrt{f^2\!\left(\tfrac{\kappa h}{\sqrt{3}}\right) + l\kappa}\,\right)
  \label{eq:bending:partition}
\end{equation}
is controlled by $\sigm$ alone and grows with $l\kappa$ at fixed surface strain.

The trap-site density follows from \cref{eq:trapdensity} and is even in $x_2$,
\begin{equation}
  \NT(x_2) = \frac{\chi}{l\,b^2}
  \left[f^2\!\left(\frac{2\kappa\lvert x_2\rvert}{\sqrt{3}}\right)
  + l\,\kappa\right],
  \label{eq:bending:NT}
\end{equation}
because both $f(\epse)$ and $\etae=\kappa$ depend on $\lvert x_2\rvert$ or are uniform.
The trapped concentration is
\begin{equation}
  \cT(x_2) = \NT(x_2)\,\thT(x_2),
  \qquad
  \thT(x_2) = \frac{\KT\,\thL(x_2)}{1 - \thL(x_2) + \KT\,\thL(x_2)},
  \label{eq:bending:cT}
\end{equation}
with $\thL=\cL/\NL$ from the outer lattice field.
Two distinct mechanisms act through the thickness.
Mean stress $\sigm$ changes the lattice concentration and trap occupancy $\thT$.
Strain gradient $\etae$ changes the trap-site density through $\NT$.
Consequently $\NT$ is even, while $\cL$ and $\thT$ are larger on the tensile side.
The trapped concentration $\cT=\NT\thT$ inherits both effects: more sites everywhere from the uniform GND term $l\kappa$, and higher trap occupancy on the tensile half from $\sigm>0$.

Thickness scaling follows at fixed surface strain $\varepsilon_s=\kappa h/2$.
Then $\kappa=2\varepsilon_s/h$, so the GND contribution to $\NT$ is proportional to $l\kappa\propto l/h$ and scales as $1/h$.
As in torsion, the SSD contribution depends only on the surface strain.
The lattice partition ratio \cref{eq:bending:partition} also grows as $h$ decreases, because the gradient term $\sqrt{l\kappa}$ raises $\lvert\sigm\rvert$ at every station, including the surfaces.

\begin{figure}[!htbp]
  \centering
  \sbox{\panelrefbox}{\includegraphics[width=0.36\textwidth]{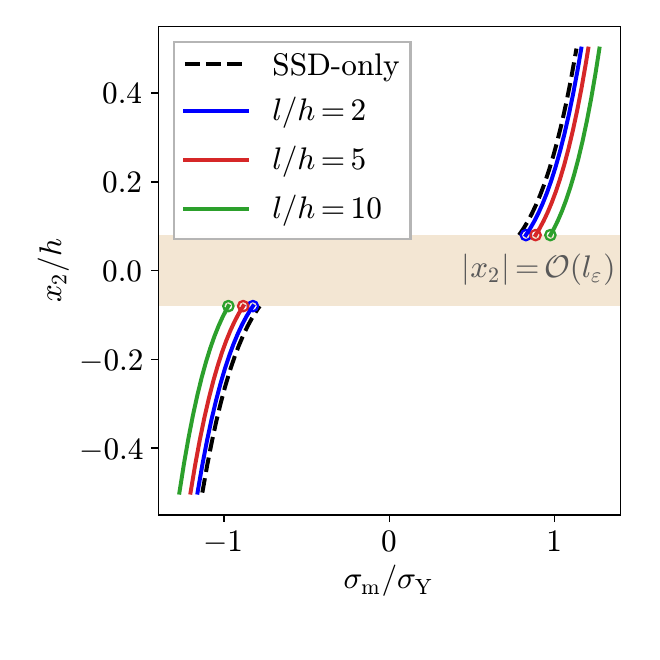}}
  \begin{subfigure}[b]{0.36\textwidth}
    \centering
    \midgraphic{\ht\panelrefbox}{\includegraphics[height=\ht\panelrefbox]{figures/fig6a.pdf}}
    \caption{}
    \label{fig:bending:fields:a}
  \end{subfigure}\hspace{1.5em}
  \begin{subfigure}[b]{0.36\textwidth}
    \centering
    \midgraphic{\ht\panelrefbox}{\includegraphics[height=\ht\panelrefbox]{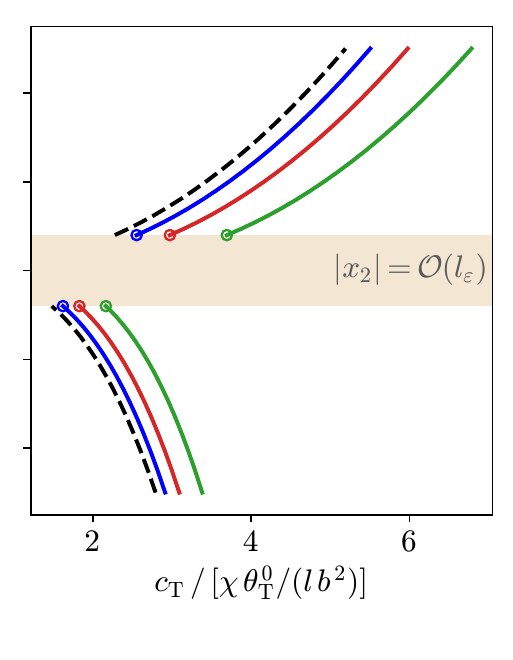}}
    \caption{}
    \label{fig:bending:fields:b}
  \end{subfigure}
  \caption{Beam bending at fixed surface strain $\varepsilon_s=0.05$: outer through-thickness fields.
    (a)~Outer mean-stress branches $\sigm^{\mathrm{out}}(x_2)$ for several $l/h$; open markers are one-sided limits at $x_2=0^{\pm}$, and the shaded band is the unresolved $\mathcal{O}(\leps)$ inner layer.
    (b)~Trapped concentration $\cT=\NT\thT$ (normalized by $\chi\thT^{0}/(l b^{2})$): even site density plus tensile occupancy bias.}
  \label{fig:bending:fields}
\end{figure}

At fixed $\varepsilon_s$, increasing $l/h$ raises $l\kappa=2\varepsilon_s l/h$, so the outer $\sigm$ branches in \cref{fig:bending:fields:a} move apart while remaining antisymmetric.
The widening branches are a direct signature of gradient hardening under uniform curvature: $\sigm$ at each station scales with $\sige$, and the gradient term $l\kappa$ raises $\sige$ everywhere by the same amount.
In \cref{fig:bending:fields:b} the even GND contribution raises $\NT$ on both halves, while tensile $\sigm$ raises $\thT$ and produces the tensile--compressive asymmetry in $\cT$.
Occupancy bias and site-density elevation therefore act together on the tensile extrados and oppose each other on the intrados.

\begin{figure}[!htbp]
  \centering
  \includegraphics[width=0.40\textwidth]{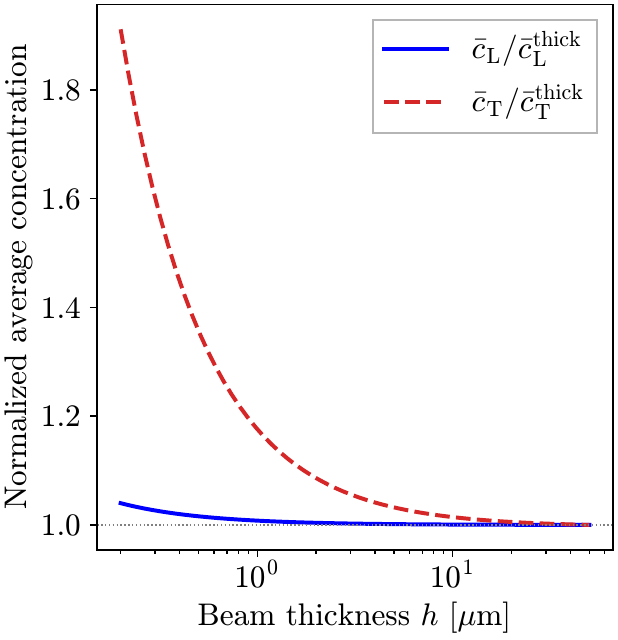}
  \caption{Normalized cross-section averages versus beam thickness at fixed $\varepsilon_s=0.05$.
    Thick-beam references $\bar c_L^{\mathrm{thick}}$ and $\bar c_T^{\mathrm{thick}}$ are the averages approached as $h\to\infty$ (equivalently, the large-$h$ plateau of each curve).
    Solid curves: $\bar c_L/\bar c_L^{\mathrm{thick}}$ and $\bar c_T/\bar c_T^{\mathrm{thick}}$.
    Averages use the outer solution.
    Excluding the band $\lvert x_2\rvert\le\leps$ changes $\bar c_T$ by less than $2\%$ for $h\ge 5\,\mu$m ($\leps\ll h$); the curves are not used as inner-layer solutions when $h$ approaches $\leps$.}
  \label{fig:bending:d}
  \label{fig:bending:size}
\end{figure}

\Cref{fig:bending:size} reports thickness scaling at fixed surface strain.
The trapped average rises sharply as $h$ decreases because $\kappa=2\varepsilon_s/h$ enters $\NT$ through the uniform GND term $l\kappa\propto l/h$ in \cref{eq:bending:NT}.
The lattice average changes more modestly: its surface partition ratio \cref{eq:bending:partition} also grows with $l/h$, but the thickness integral of an antisymmetric $\sigm$ field leaves $\bar c_L$ closer to the reservoir value.
The figure therefore separates a strong $1/h$ trap-site (hence trapped-average) effect from a weaker mean-stress enrichment of the lattice reservoir, the central mechanical--chemical competition that bending introduces beyond torsion.
Excluding a finite center band $\lvert x_2\rvert\le\leps$ does not materially change those outer averages wherever $\leps\ll h$.

\subsection{Spherical void growth}
\label{sec:void}
\label{sec:void:growth}

\begin{figure}[htbp]
  \centering
  \includegraphics[width=0.26\textwidth]{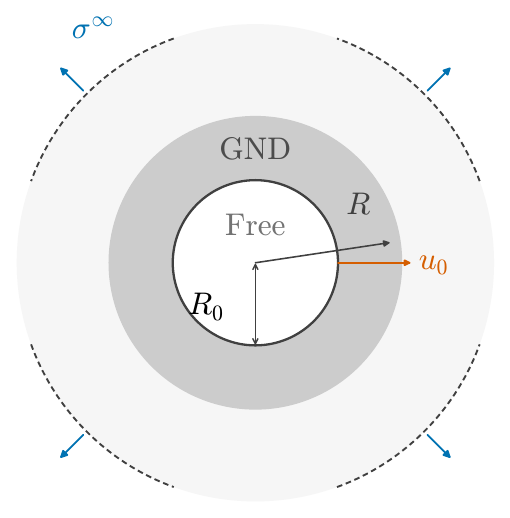}
  \caption{Spherical void of radius $R_0$ in an infinite solid under remote hydrostatic tension $\sigma^{\infty}$.
    The wall is traction-free with radial displacement $u_0$; the shaded shell is the near-surface GND layer; the dashed outer arcs indicate the unbounded far field.}
  \label{fig:void:a}
\end{figure}

Spherical void growth localizes the material size effect because the strain gradient is set by the void radius, not by an externally imposed structural length.
A void of radius $R_0$ expands in an infinite incompressible MSG solid under remote hydrostatic tension $\sigma^{\infty}$ (\cref{fig:void:a}).
The wall is traction-free under the lower-order CMSG closure; incompressibility fixes the radial displacement field from the surface expansion $u_0$; the working mean-stress closure is $\sigm\approx H$.
Both the strain and the strain gradient decay away from the surface, but at different rates, producing a thin near-surface GND layer in which geometrically necessary dislocations dominate trapping.

Incompressibility gives the radial displacement, from which the strain and strain gradient follow \cite{huang2000},
\begin{equation}
  u_R = \frac{R_0^2}{R^2}\,u_0,
  \qquad
  \epse = \frac{2 R_0^2}{R^3}\,u_0,
  \qquad
  \etae = 3\sqrt{\frac{5}{2}}\,\frac{R_0^2}{R^4}\,u_0.
  \label{eq:void:invariants}
\end{equation}
The strain falls as $R^{-3}$ while the strain gradient falls as $R^{-4}$, because each spatial derivative in $\eta_{ijk}=u_{k,ij}$ adds one inverse power of length.
The relevant comparison is the density ratio
$\rhoG/\rhoS = l\etae/f^2(\epse) \propto R^{6N-4}$.
That ratio grows toward the wall as $R$ decreases only for $N<2/3$.
The selected $N=0.2$ satisfies the condition, so the geometrically necessary population is confined to a near-surface GND layer.

The flow stress and deviatoric stress are
\begin{equation}
  \sige = \sigY\sqrt{f^2(\epse)+l\etae},
  \qquad
  s_{RR}=-2s_{\theta\theta}=-2s_{\phi\phi}=-\tfrac{2}{3}\sige.
  \label{eq:void:flowstress}
\end{equation}
Integrating radial equilibrium from the traction-free surface (\cref{app:hydrostatic}) gives the mean stress and the remote tension
\begin{equation}
  \sigm(R) = \frac{2}{3}\,\sige(R)
  + 2\int_{R_0}^{R}\frac{\sige(R')}{R'}\,\rd R',
  \qquad
  \sigma^{\infty} = 2\int_{R_0}^{\infty}\frac{\sige(R)}{R}\,\rd R .
  \label{eq:void:sigm}
\end{equation}
For the power-law hardening of \cref{eq:flowstress} these integrals have no elementary antiderivative, so $\sigm(R)$ and $\sigma^{\infty}$ are evaluated by numerical quadrature of $\sige(R)/R$; the wall trap fields below remain closed form.
The mean stress rises from its wall value $\tfrac{2}{3}\sige(R_0)$ toward the remote hydrostatic tension $\sigma^{\infty}$.
The strain gradient, and hence the trap-site density, is instead largest at the wall.

Four local hydrogen quantities are kept distinct: the local trap-site density $\NT(R)=\chi\rhoT(R)/b$; the trap occupancy $\thT(R)$, set by the local chemical potential through \cref{eq:oriani}; their product, the trapped concentration; and the lattice concentration, which follows from $\sigm$ alone,
\begin{equation}
  \NT(R) = \frac{\chi}{l\,b^2}\left[f^2\big(\epse(R)\big) + l\,\etae(R)\right],
  \qquad
  \cT(R) = \NT(R)\,\thT(R),
  \qquad
  \cL(R) = \cL^0 \exp\!\left(\frac{\sigm(R)\,\VH}{R T}\right).
  \label{eq:void:hydrogen}
\end{equation}
These four local quantities scale differently with $R_0$ and must not be conflated.
A volume inventory $\int_{R_0}^{\infty}\cT(R)\,4\pi R^{2}\,\rd R$ is not finite for the pure power-law far field used here: with $\epse\propto R^{-3}$, the SSD integrand scales as $R^{2-6N}$ and diverges for $N\le 1/2$.
Discussion is therefore restricted to the local wall fields and to the convergent GND areal capacity defined below.

At the void wall, with $\delta=u_0/R_0$,
\begin{equation}
  \rhoG(R_0)
  = 3\sqrt{\frac{5}{2}}\;\frac{\delta}{b\,R_0},
  \qquad
  \cT(R_0) = \frac{\chi\,\thT(R_0)}{l\,b^2}
  \left[f^2(2\delta) + 3\sqrt{\tfrac{5}{2}}\;\frac{l\,\delta}{R_0}\right].
  \label{eq:void:cTsurface}
\end{equation}
At fixed characteristic strain the GND contribution to the trap-site density scales as $1/R_0$, since $l\etae(R_0)=3\sqrt{5/2}\,l\delta/R_0$.
The SSD term depends only on $\delta$.
The wall trapped concentration also depends on $\thT(R_0)$, which varies with size through the wall mean stress, so $\cT(R_0)$ does not follow an exact $1/R_0$ law.

Because $\etae\propto R^{-4}$, the GND part of $\NT$ yields an exact geometric capacity per unit wall area,
\begin{equation}
  \gN^{\mathrm{GND}}
  = \frac{1}{4\pi R_0^{2}}
  \int_{R_0}^{\infty}\NT^{\mathrm{GND}}(R)\,4\pi R^{2}\,\rd R
  = 3\sqrt{\frac{5}{2}}\;\frac{\chi\,\delta}{b^{2}},
  \label{eq:void:areal}
\end{equation}
independent of $R_0$ at fixed $\delta$ because the layer thickness scales with $R_0$.
The corresponding occupancy-weighted inventory per unit wall area is
\begin{equation}
  \gT^{\mathrm{GND}}
  = \gN^{\mathrm{GND}}\,\bar{\thT}^{\mathrm{GND}},
  \qquad
  \bar{\thT}^{\mathrm{GND}}
  = R_0\int_{R_0}^{\infty}\frac{\thT(R)}{R^{2}}\,\rd R,
  \label{eq:void:areal:H}
\end{equation}
and may still depend on $R_0$ through the radial mean-stress field.

Setting the GND term equal to the SSD term in \cref{eq:void:cTsurface} gives the wall crossover
\begin{equation}
  R_0 \lesssim 3\sqrt{\frac{5}{2}}\;\frac{l\,\delta}{f^2(2\delta)}.
  \label{eq:void:crossover}
\end{equation}
For $\delta=0.2$ and \cref{tab:params}, the crossover is $R_0\approx 0.55\,\mu$m.
Below that radius most wall trap sites are geometrically necessary.

Physically, the near-surface GND layer is a shell of elevated dislocation content created because the lattice must curve around the expanding void.
That shell raises the local trap-site density, which is largest at the wall.
Wall occupancy $\thT(R_0)$ is lower than in the remote field because $\sigm(R_0)=\tfrac{2}{3}\sige(R_0)$ lies below $\sigma^{\infty}$, yet for the parameters shown the rise in $\NT$ through the GND term $3\sqrt{5/2}\,l\delta/R_0$ outweighs that chemical suppression of $\thT$, so $\cT$ still peaks at the wall.
The present model contains no decohesion criterion; the statement concerns where hydrogen accumulates, not hydrogen-assisted fracture.

\begin{figure}[!htbp]
  \centering
  \includegraphics[width=0.40\textwidth]{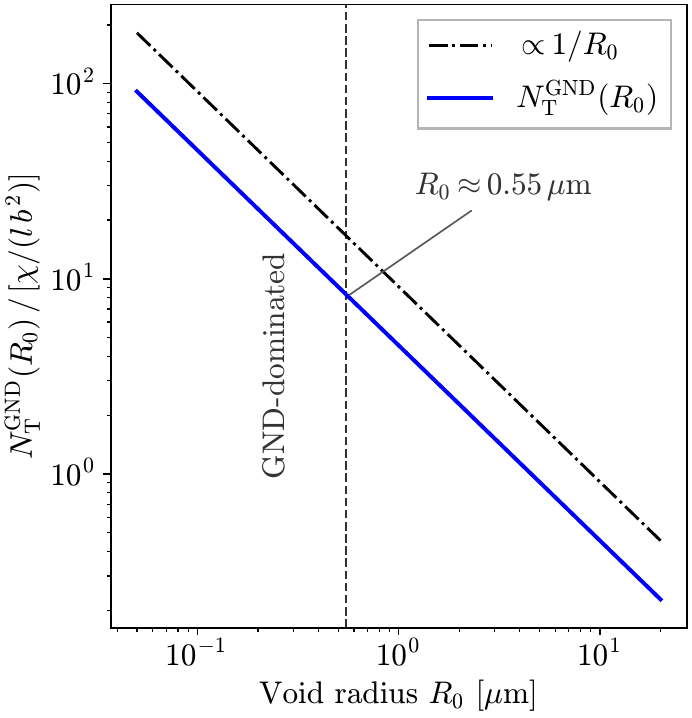}
  \caption{Wall GND trap-site density $N_{\mathrm{T}}^{\mathrm{GND}}(R_0)=\chi\rhoG(R_0)/b$ versus void radius at fixed expansion ratio $\delta=0.2$, in units of $\chi/(l b^{2})$.
    The solid curve is the exact $1/R_0$ wall value; the slope triangle marks that scaling.
    The dashed vertical line is the SSD--GND wall crossover $R_0\approx 0.55\,\mu$m from \cref{eq:void:crossover}.}
  \label{fig:void:b}
  \label{fig:void:scale}
\end{figure}

\begin{figure}[!htbp]
  \centering
  \sbox{\panelrefbox}{\includegraphics[width=0.36\textwidth]{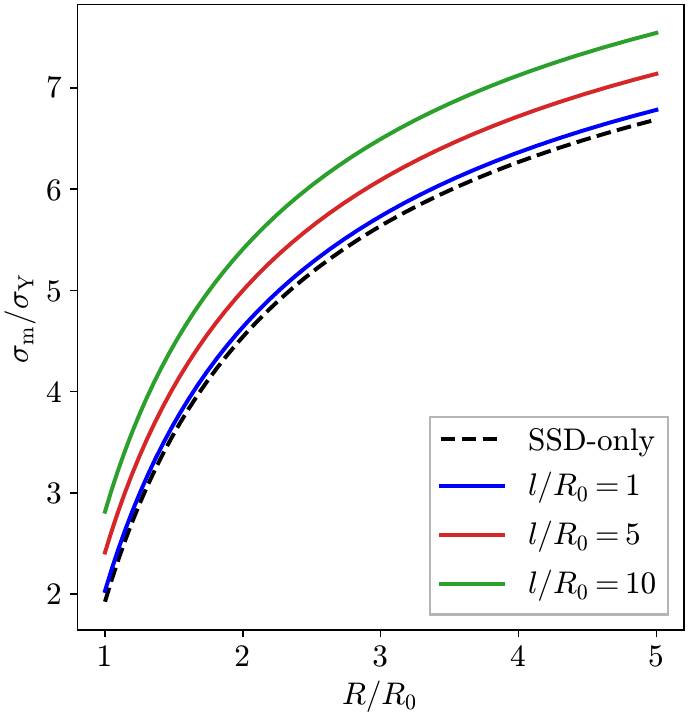}}
  \begin{subfigure}[b]{0.36\textwidth}
    \centering
    \midgraphic{\ht\panelrefbox}{\includegraphics[width=\linewidth]{figures/fig9b.pdf}}
    \caption{}
    \label{fig:void:c}
  \end{subfigure}\hspace{1.5em}
  \begin{subfigure}[b]{0.36\textwidth}
    \centering
    \midgraphic{\ht\panelrefbox}{\includegraphics[width=\linewidth]{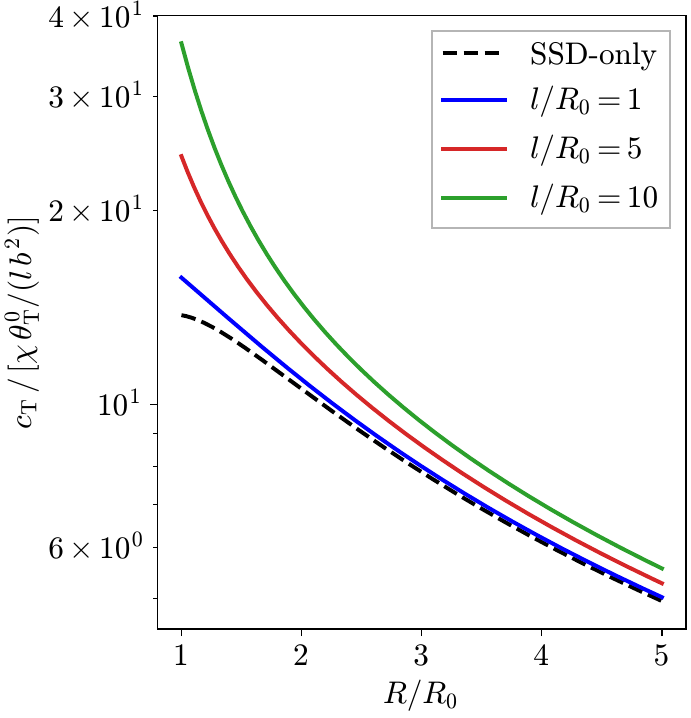}}
    \caption{}
    \label{fig:void:d}
  \end{subfigure}
  \caption{Spherical void growth under remote hydrostatic tension at fixed $\delta=0.2$.
    (a)~Mean stress $\sigm/\sigY$ from quadrature of \cref{eq:void:sigm}, rising from the wall value $\tfrac{2}{3}\sige(R_0)$ toward $\sigma^{\infty}$.
    (b)~Trapped concentration $\cT$ normalized by $\chi\thT^{0}/(l b^{2})$, peaking at the wall where the near-surface GND contribution to $\NT$ is largest.}
  \label{fig:void:fields}
\end{figure}

\Cref{fig:void:scale} isolates the wall GND trap-site scaling: smaller voids impose a sharper local lattice curvature at fixed $\delta$, so $N_{\mathrm{T}}^{\mathrm{GND}}(R_0)$ follows the exact $1/R_0$ law of \cref{eq:void:cTsurface}.
To the left of the crossover most wall sites are geometrically necessary; to the right the SSD term $f^2(2\delta)$ dominates the Taylor sum.
\Cref{fig:void:fields} connects each radial trend to its governing term.
In \cref{fig:void:c}, $\sigm$ rises away from the wall because plastic work stored in the expanding shell raises the hydrostatic stress even though the surface itself cannot sustain a normal traction.
In \cref{fig:void:d}, $\cT$ peaks at the wall because $\etae\propto R^{-4}$ confines the GND contribution to $\NT$ to a thin near-surface layer, while $\epse\propto R^{-3}$ decays more slowly.
Comparing the wall values of those two fields: the GND enhancement of $\NT(R_0)$ outweighs the reduction of $\thT(R_0)$ associated with the lower wall mean stress, so trap-site enhancement dominates chemical suppression for the parameters shown.
At fixed $\delta$ the geometric GND capacity per unit wall area \cref{eq:void:areal} is independent of $R_0$, while the occupancy-weighted inventory \cref{eq:void:areal:H} may still vary through $\bar{\thT}^{\mathrm{GND}}$.
Independent verification of \cref{eq:void:flowstress,eq:void:sigm} against a two-dimensional axisymmetric finite-element boundary value solver is given in \cref{app:si:void:verify}.
Mean stress and trap-site density peak at different radii; hydrogen accumulates where the near-surface GND density peaks.

\section{Unified size scaling and physical interpretation}
\label{sec:scaling}

\subsection{Unified trap-site size scaling}
\label{sec:scaling:generic}

All three one-way solutions share a single scaling for the trap-site density.
If the deformation varies over a characteristic structural length $L$ at a characteristic strain $\varepsilon^\ast$, then $\etae\sim\varepsilon^\ast/L$ and \cref{eq:trapdensity} gives
\begin{equation}
  \NT \;\sim\; \frac{\chi}{l b^2}
  \left[\,\underbrace{f^2(\varepsilon^\ast)}_{\text{SSD}}
  \;+\; \underbrace{\frac{l\,\varepsilon^\ast}{L}}_{\text{GND}}\,\right].
  \label{eq:disc:generic}
\end{equation}
The SSD term recovers the gradient-free contribution $\rhoS=f^2(\varepsilon^\ast)/(l b)$ of \cref{eq:trap:split}; it depends on strain alone and is independent of size.
The GND term recovers $\rhoG=\etae/b\sim\varepsilon^\ast/(b L)$; at fixed $\varepsilon^\ast$ the GND contribution to trap-site density scales as $1/L$.
Algebraically, the local $1/L$ dependence in \cref{eq:disc:generic} follows directly once kinematic scaling $\etae\sim\varepsilon^\ast/L$ in $\rhoG=\etae/b$ is paired with the linear core-site closure $\NT=\chi\rhoT/b$.
The canonical solutions show how that local site-density scaling combines with the problem-specific mean stress $\sigm$, giving a stress-free linear-$1/a$ volume uptake in torsion (\cref{eq:torsion:uptake,eq:torsion:Q_init}), an even-site and odd-occupancy split in bending (\cref{eq:bending:partition,eq:bending:NT,eq:bending:cT}), and a size-invariant areal GND capacity $\gN^{\mathrm{GND}}$ weighted by size-dependent $\thT(R)$ in void growth (\cref{eq:void:areal,eq:void:areal:H}).

The characteristic structural length $L$ is fixed by the kinematics of each problem.
In wire torsion, $\etae=\kappa$ and the surface strain is $\Gamma=\kappa a$, so $L=a$ and $\varepsilon^\ast\sim\Gamma$, recovering the GND piece $l\Gamma/a$ of \cref{eq:torsion:uptake}.
In beam bending, $\etae=\kappa$ and the surface strain is $\varepsilon_s=\kappa h/2$, so $L=h$ and $\varepsilon^\ast\sim\varepsilon_s$, recovering $l\kappa=2\varepsilon_s l/h$ in \cref{eq:bending:NT}.
In spherical void expansion, $\etae(R_0)\propto\delta/R_0$ at fixed expansion ratio $\delta$, so $L=R_0$ and $\varepsilon^\ast\sim\delta$, recovering the wall term $3\sqrt{5/2}\,l\delta/R_0$ of \cref{eq:void:cTsurface}.
Exact geometric prefactors differ among the three problems, and the torsional cross-sectional average of the SSD contribution contains the factor $1/(N+1)$, but none of these prefactors alters the common $1/L$ scaling of the GND trap-site contribution.

That common scaling is specific to the Taylor-based identification of $\rhoT$.
MSG makes the link immediate because the same density that enters $\sige$ also enters $\NT$.
Other strain-gradient theories can harden through an invariant of $\eta_{ijk}$ without naming a dislocation density; for those theories an independent trap law must still be supplied before a $1/L$ trap-site scaling can be claimed.

\subsection{Physical implications}
\label{sec:scaling:implications}

As established in \cref{sec:bending}, stress drift and trapping act on different fields.
Mean stress $\sigm$ sets trap occupancy.
Strain gradient $\etae$ sets the number of trap sites.
Torsion isolates the trap channel because $\sigm\approx0$.
Bending and void growth activate both channels: lattice hydrogen is enriched where $\sigm>0$, while $\NT$ is elevated wherever $l\etae$ is large.

The GND-dominated regime is the range of $L$ in which the second term of \cref{eq:disc:generic} exceeds the first, or equivalently $L\lesssim l\varepsilon^\ast/f^2(\varepsilon^\ast)$ from \cref{eq:gnddominance}.
In that regime the majority of trap sites are geometrically necessary, so trap-site capacity inherits the size sensitivity of the strain gradient, not the strain-hardening law.
For the parameters of \cref{tab:params} this regime lies at micron and submicron $L$.

Possible experimental observables follow from the separated mechanisms.
A desorption measurement on wires twisted to fixed surface strain would, if the traps survive unloading, give a mean trapped concentration with a linear $1/a$ contribution whose slope is set by the GND trap-site term (\cref{sec:torsion}).
The bending surface partition ratio \cref{eq:bending:partition} grows with decreasing $h$ and would supply an independent estimate of $l$ if lattice concentrations can be resolved through the thickness.
Direct size-resolved hydrogen desorption or permeation measurements on micron-diameter twisted wires or micron-thick bent foils have not yet been reported, so both observables remain open experimental tests.

Gradient hardening raises the resistance of small voids to growth.
The same near-surface GND layer raises the local trap-site density as $1/R_0$ at fixed expansion \cref{eq:void:cTsurface}.
That wall-localized GND fraction requires $N<2/3$, which holds for the selected $N=0.2$.
A secondary HELP extension of that competition appears in \cref{sec:cavitation}.

Previous studies that combine Taylor-based or strain-gradient plasticity with hydrogen transport report the same qualitative trends, i.e., elevated mean stress in gradient zones and sharply increased trap-site density where plastic strain gradients are large \cite{martinez2016ijhe,martinez2016acta,isfandbod2021,fernandez2020,cupertino2022,yuan2022ijp,lindblom2025}, which is consistent with the analytical fields derived here, and the canonical benchmarks above complement those crack, notch, and polycrystal finite-element studies by separating the occupancy and trap-capacity channels in closed form.

\section{Hydrogen-sensitive cavitation}
\label{sec:cavitation}
\label{sec:void:cavitation}

The one-way calculations of \cref{sec:canonical} use only the trap-density closure \cref{eq:trapdensity}.
Here a secondary, independent assumption is introduced: continuum HELP softening, in which hydrogen reduces the local flow resistance \cite{beachem1972,birnbaum1994,robertson2015,neimitz2010,ahn2007}.
The HELP law is phenomenological and secondary to the analytical one-way contribution; it does not follow from the Taylor-density closure or from the MSG intrinsic length $l$.
Under Oriani equilibrium the trap occupancy $\thT$ depends on $\thL$ and $\KT$ alone, so the amplitude law responds to occupancy, not to the total trap-site density.
The calculation therefore illustrates stress--occupancy feedback in an MSG solid and does not inherit the $1/L$ trap-site scaling of \cref{sec:canonical}.

\subsection{Finite-strain kinematics and equilibrium}
\label{sec:cavitation:kinematics}

\begin{figure}[htbp]
  \centering
  \includegraphics[width=0.28\textwidth]{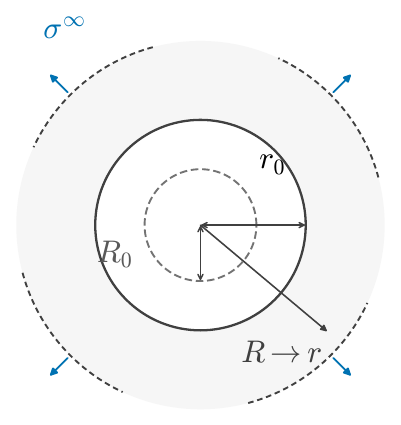}
  \caption{Finite-strain cavitation geometry.
    An initially spherical void of radius $R_0$ expands to current radius $r_0$ under remote hydrostatic tension $\sigma^{\infty}$; material radii $(R,r)$ are related by incompressibility.
    Dashed outer arcs indicate the unbounded far field.}
  \label{fig:cavitation:geom}
\end{figure}

Cavitation is unbounded void growth at high remote mean stress \cite{bishop1945,huang1991}.
Elasticity and finite strain are retained \cite{huang1991,huang2000}.
\Cref{fig:cavitation:geom} shows the geometry: an initially spherical void of radius $R_0$ expands to current radius $r_0$ in an infinite solid under remote hydrostatic tension $\sigma^{\infty}$.

With initial and current material radii $R$ and $r$, incompressibility requires
\begin{equation}
  R^3 - R_0^3 = r^3 - r_0^3.
  \label{eq:cav:incompressibility}
\end{equation}
The finite-strain effective strain and effective strain gradient are \cite{huang2000}
\begin{equation}
  \epse = 2\ln\frac{r}{R}
        = \frac{2}{3}\ln\!\frac{r^3}{\,r^3 - r_0^3 + R_0^3\,},
  \qquad
  \etae = 3\sqrt{\frac{5}{2}}\left(\frac{1}{R} - \frac{1}{r}\right),
  \label{eq:cav:invariants}
\end{equation}
with $R=(r^3-r_0^3+R_0^3)^{1/3}$.
Elastic--power-law hardening is written with the hydrogen-free reference yield stress $\sigY^{\,0}$,
\begin{equation}
  f(\epse) = \begin{cases}
    \dfrac{E\,\epse}{\sigY^{\,0}}, & \epse \le \sigY^{\,0}/E,\\[2ex]
    \left(\dfrac{E\,\epse}{\sigY^{\,0}}\right)^{N}, & \epse > \sigY^{\,0}/E .
  \end{cases}
  \label{eq:cav:elasticplastic}
\end{equation}
Radial equilibrium in the current configuration (\cref{app:hydrostatic}) gives
\begin{equation}
  \sigma^{\infty}(r_0) =
  2\int_{r_0}^{\infty}\frac{\sige(r)}{r}\,\rd r ,
  \qquad
  \sigm(r) = \frac{2}{3}\,\sige(r)
  + 2\int_{r_0}^{r}\frac{\sige(r')}{r'}\,\rd r'.
  \label{eq:cav:remote}
\end{equation}
Higher-order stress terms proportional to $\leps^2$ are omitted.
The cavitation stress is the maximum remote stress over the growth history,
\begin{equation}
  \sigma_c = \max_{r_0 \ge R_0}\;\sigma^{\infty}(r_0).
  \label{eq:cav:sigmac}
\end{equation}

\subsection{HELP softening formulations}
\label{sec:cavitation:help}

A minimal continuum HELP law is
\begin{equation}
  \sigY(\thT) = \sigY^{\,0}\left(1 - \xi\,\thT\right),
  \qquad 0 \le \xi < 1.
  \label{eq:help}
\end{equation}
Using fractional trap occupancy $\thT\in[0,1]$ as the softening variable in \cref{eq:help} follows the elastic-shielding view of HELP \cite{birnbaum1994,robertson2015}, where core hydrogen screens short-range dislocation--obstacle interactions (and lowers kink-pair barriers in bcc iron) in proportion to the fractional coverage along each line.
Writing \cref{eq:help} with $\thT$ avoids double counting $\rhoT$ (as $\cT=\NT\thT$ would), keeps $1-\xi\thT\in(1-\xi,1]$ strictly positive as $\thT\to 1$ at high triaxiality, and reduces in the dilute limit ($\KT\thL\ll 1$, $\thT\approx(\KT/\NL)\cL$) to the linear-in-concentration softening laws of Liang et al.~\cite{neimitz2010} and Ahn et al.~\cite{ahn2007}.
Under the open-system Oriani condition used here, $\thT$ depends only on $(\sigm,\thL^0,\KT)$ and not on $\NT$; in a closed system with finite hydrogen or under rapid expansion, large near-wall $\NT\propto 1/R_0$ could locally deplete $\thL$ and moderate $\thT$.

Because $l=3\alpha^2(\mu/\sigY)^2 b$, any change of $\sigY$ at fixed $\mu$ and $b$ changes $l$ unless that algebraic relation is deliberately broken.
Three non-equivalent formulations are therefore possible.

\paragraph{Formulation A: fixed intrinsic length.}
Hold $l$ at its hydrogen-free value $l_0=3\alpha^2(\mu/\sigY^{\,0})^2 b$ and reduce only the flow-stress amplitude,
\begin{equation}
  \sige(r) = \sigY^{\,0}\big[1 - \xi\,\thT(r)\big]\,
  \sqrt{f^2\big(\epse(r)\big) + l_0\,\etae(r)},
  \label{eq:cav:softenedflow}
\end{equation}
with $f$ evaluated from \cref{eq:cav:elasticplastic} using the fixed reference $\sigY^{\,0}$.
This is a phenomenological amplitude reduction at fixed $l$, not MSG-consistent Taylor softening.
Formulation~A is recorded for comparison and is not the computed law.

\paragraph{Formulation B: locally Taylor-consistent algebra.}
Update $\sigY$, $l$, and the hardening normalization with the local $\sigY(\thT)$,
\begin{equation}
  l(\thT) = \frac{l_0}{\bigl(1-\xi\,\thT\bigr)^2},
  \qquad
  \sige = \sigY(\thT)\sqrt{f^2\big(\epse;\sigY(\thT)\big)+l(\thT)\,\etae}.
  \label{eq:cav:Bfull}
\end{equation}
At fixed $\etae$, the absolute GND contribution inside $\sige^2$ is independent of $\sigY$, so softening raises the relative GND share because the SSD part softens.
Formulation~B is left as an algebraic alternative and is not computed here.

\paragraph{Formulation C: softened obstacle strength at fixed dislocation density.}
Keep the hydrogen-free MSG density $\rhoT=[f^{2}(\epse)+l_0\etae]/(l_0 b)$ and apply softening only to the Taylor obstacle strength.
The stress law is \cref{eq:cav:softenedflow}, while $\NT=\chi\rhoT/b$ uses that hydrogen-free $\rhoT$ and is unchanged by hydrogen.
The numerical maps below use Formulation~C.

\subsection{Fixed-point iteration and size--concentration trends}
\label{sec:cavitation:numerics}
\label{sec:cavitation:trends}

\begin{figure}[!htbp]
  \centering
  \begin{subfigure}[t]{0.40\textwidth}
    \centering
    \includegraphics[width=\linewidth]{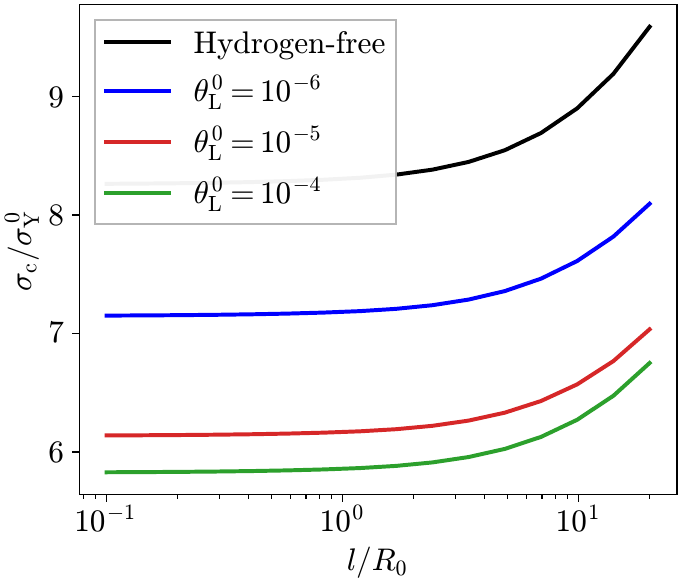}
    \caption{}
    \label{fig:cavitation:a}
  \end{subfigure}\hspace{1.0em}
  \begin{subfigure}[t]{0.40\textwidth}
    \centering
    \includegraphics[width=\linewidth]{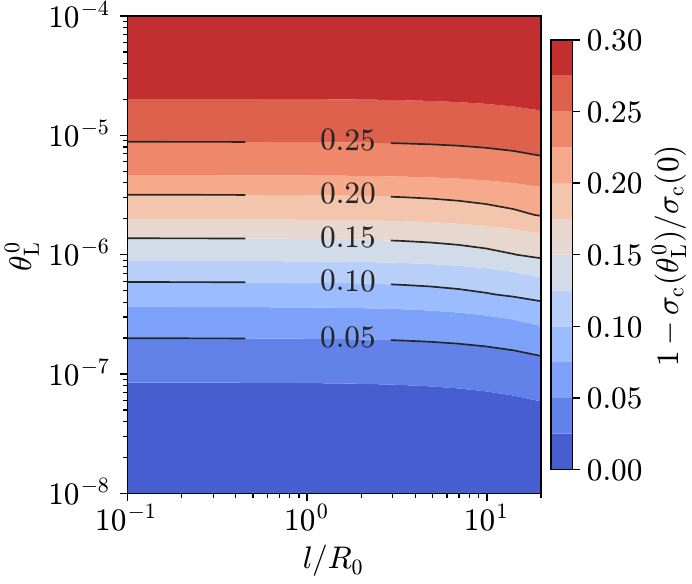}
    \caption{}
    \label{fig:cavitation:b}
  \end{subfigure}
  \caption{Hydrogen-sensitive cavitation under Formulation~C ($\xi=0.3$).
    (a)~Cavitation stress $\sigma_c/\sigY^{0}$ versus $l/R_0$: gradient strengthening raises $\sigma_c$ with decreasing void size, while $\thT$-dependent softening partially offsets that rise.
    (b)~Relative knockdown $1-\sigma_c(\thL^0)/\sigma_c(0)$ increases with both reservoir occupancy and $l/R_0$.}
  \label{fig:cavitation}
\end{figure}

Under any of the three formulations the fields are coupled: $\sige$ determines $\sigm$, which determines $\thL$ and $\thT$, which in turn determine $\sige$.
The implicit problem is solved by fixed-point iteration
\begin{equation}
  \sige^{(k)} \;\longrightarrow\; \sigm^{(k)}
  \;\longrightarrow\; \thL^{(k)} \;\longrightarrow\; \thT^{(k)}
  \;\longrightarrow\; \sige^{(k+1)},
  \label{eq:cav:fixedpoint}
\end{equation}
starting from the uniform reservoir-equilibrium occupancy $\thT=\thT^0$.
For Formulation~C the update is $\mathrm{soft}^{(k+1)}=1-\xi\,\thT^{(k)}$, with $\sige=\mathrm{soft}\,\sigY^{\,0}\sqrt{f^2+l_0\etae}$ and $\NT$ held at the hydrogen-free Taylor density.
The iteration used for \cref{fig:cavitation} employs a logarithmically spaced radial mesh $r/r_0\in[1,s_{\max}]$ with $s_{\max}=10^{3}$ and $n=1500$ points, trapezoidal quadrature of \cref{eq:cav:remote}, and termination when $\max_r\lvert\mathrm{soft}^{(k+1)}-\mathrm{soft}^{(k)}\rvert < 10^{-10}$.
The cavitation stress is obtained by maximizing $\sigma^{\infty}(r_0)$ over $r_0/R_0\in[1.02,6]$ with $50$ stations.
Under these settings the map converged for every $(l/R_0,\thL^0)$ pair reported in \cref{fig:cavitation}; representative mesh, far-field truncation ($s_{\max}\to 10^4$), and window ($r_0/R_0$ up to $40$) checks change $\sigma_c$ by less than $0.01\%$ in the gradient-stiffened regime ($l/R_0\ge 1$) and by at most $0.15\%$ as $l/R_0=0.1$ approaches the classical cavitation asymptote.

\Cref{fig:cavitation:a} separates the two competing effects.
Without hydrogen, $\sigma_c$ rises with $l/R_0$ because the near-wall strain gradient raises $\sige$ and therefore the remote tension required to continue void growth \cite{huang2000}.
With hydrogen, the same elevated $\sigm$ in the plastic shell raises $\thL$ and $\thT$ through Oriani equilibrium, so the amplitude factor $1-\xi\thT$ is smallest where the stress field is most tensile.
For large $R_0$ the gradient zone is weak and HELP acts as an almost uniform knockdown.
For submicron $R_0$ at fixed $l$, both the gradient contribution to $\sige$ and the stress--occupancy loop intensify, so the absolute separation between hydrogen-free and hydrogen-charged cavitation stresses grows even though $\xi$ is fixed.
Physically, smaller voids are harder to grow because of GND strengthening, yet the same concentrated hydrostatic field loads the HELP amplitude more heavily; the net cavitation stress still rises with $l/R_0$, but by less than the hydrogen-free MSG prediction.

\Cref{fig:cavitation:b} removes the mechanical baseline by plotting the relative knockdown.
At fixed $l/R_0$ the knockdown grows with reservoir occupancy $\thL^0$ because higher $\thL$ raises $\thT$ everywhere through \cref{eq:oriani}.
At fixed $\thL^0$ the knockdown grows with $l/R_0$ because smaller voids concentrate plastic strain gradients near the wall, raising $\sigm$, $\thL$, and $\thT$ in the same region where $\sige$ is already elevated by $l_0\etae$.
The map therefore supports a concrete conclusion under Formulation~C: gradient strengthening and occupancy-dependent softening can intensify together as $R_0$ falls, so HELP lowers the MSG cavitation size effect without removing it.

Continuum void-growth and localization studies typically explore maximum flow-stress reductions across $\xi\in[0.1,0.5]$ \cite{neimitz2010,ahn2007}.
\Cref{tab:xi} summarizes the resulting sensitivity of $\sigma_c/\sigY^{\,0}$ at $\thL^0=10^{-5}$.

\begin{table}[!htbp]
  \centering
  \caption{Sensitivity of normalized cavitation stress $\sigma_c/\sigY^{\,0}$ (with relative knockdown $1-\sigma_c(\thL^0)/\sigma_c(0)$ in parentheses) to the HELP softening parameter $\xi$ under Formulation~C at $\thL^0=10^{-5}$ ($\sigma_c(0)/\sigY^{\,0}=8.263$, $8.305$, and $8.909$ for $l/R_0=0.1$, $1.0$, and $10.0$).}
  \label{tab:xi}
    \begin{tabular}{lllll}
    \toprule
    $l/R_0$ & $\xi=0.1$ & $\xi=0.2$ & $\xi=0.3$ (baseline) & $\xi=0.5$ \\
    \midrule
    $0.1$  & $7.532\;(8.8\%)$ & $6.823\;(17.4\%)$ & $6.140\;(25.7\%)$ & $4.857\;(41.2\%)$ \\
    $1.0$  & $7.569\;(8.9\%)$ & $6.856\;(17.4\%)$ & $6.168\;(25.7\%)$ & $4.878\;(41.3\%)$ \\
    $10.0$ & $8.106\;(9.0\%)$ & $7.327\;(17.8\%)$ & $6.577\;(26.2\%)$ & $5.173\;(41.9\%)$ \\
    \bottomrule
  \end{tabular}
\end{table}

Because $\thT$ in the high-triaxiality plastic shell lies near saturation ($\thT\approx 0.75\text{--}0.96$ across $\xi\in[0.1,0.5]$), the relative knockdown scales nearly linearly with $\xi$ ($0.82\,\xi$ to $0.90\,\xi$, and $0.86\,\xi$--$0.87\,\xi$ at $\xi=0.3$), while $\sigma_c/\sigY^{\,0}$ continues to rise monotonically with $l/R_0$ across the entire range $\xi\in[0.1,0.5]$.

\section{Assumptions and limitations}
\label{sec:limitations}

The principal restrictions that delimit interpretation are collected here; problem-specific approximations have already been stated where they are used.

The mechanical analysis uses deformation theory under proportional loading, so load reversals and path changes require flow theory or conventional MSG \cite{huang2004,qu2004}.
Hydrogen transport is treated at equilibrium: the lattice flux vanishes when the hold time greatly exceeds $L^{2}/\DL$, with the body open to a fixed chemical-potential reservoir; transient diffusion and closed-system redistribution lie outside the present solutions.
The Boltzmann reduction of \cref{eq:boltzmann} assumes dilute lattice occupancy $\thL\ll 1$, and eigenstrain stresses from lattice dilatation by dissolved hydrogen are omitted.
In \cref{eq:muL}, dissolved hydrogen is treated through isotropic dilatational distortion with constant $\VH$, leaving out hydrogen-induced changes in the elastic moduli and non-spherical lattice distortions \cite{hirth1980,sofronis1989}.

Mean-stress expressions use the lower-order MSG/CMSG closure $\sigm\approx H$, matching deformation-theory CMSG \cite{huang2004}; retaining the $\mathcal{O}(\leps^2)$ void terms in \cref{eq:app:huang44} shifts $\cL$ by less than $0.6\%$ for $\beta=1$ and $\leps/L\lesssim 0.1$ (\cref{sec:theory:msg,app:hydrostatic:void}).
As structural sizes or gradient zones shrink toward $\leps$ ($\leps/L\gtrsim 0.3$, within $\lvert x_2\rvert\lesssim\leps$ at the bending neutral axis in \cref{sec:bending}, or within $\mathcal{O}(\leps)$ of a sharp crack tip), higher-order stress effects become noticeable and continuum MSG reaches its mesoscale limit \cite{huang2000,huang2004}.

Only dislocation-core traps with a prototype $\chi=1$ sites per Burgers vector magnitude of line are retained; grain boundaries, precipitates, and vacancies are omitted.
The Taylor density used for hardening is an effective forest measure, so $\NT=\chi\rhoT/b$ is a constitutive closure, not an exact geometric line count.
A size-independent pre-existing trap density $\NT^{0}$ lowers $Q-1$ according to \cref{eq:torsion:Q_init} (by less than $0.04\%$ for annealed $\rho_0\sim 10^{12}$\,m$^{-2}$ at $\Gamma=0.1$) and drops out of the dimensional $1/a$ desorption slope.
In \cref{sec:cavitation}, the scalar amplitude law \cref{eq:help} leaves out slip-system screw/edge differences and dynamic recovery, assumes an open reservoir so high near-wall $\NT\propto 1/R_0$ does not deplete $\thT$, and omits hydrogen-enhanced decohesion (HEDE) and vacancy-clustering fracture criteria; $\sigma_c$ thus measures plastic cavitation instability alone.
The void fields of \cref{sec:void:growth} assume remote hydrostatic tension; under the pure power-law far field only local wall fields and the convergent geometric GND capacity \cref{eq:void:areal} are retained.

\section{Conclusions}
\label{sec:conclusion}

Analytical descriptions of size-dependent hydrogen trapping remain limited because plastic hardening, mean-stress redistribution, and dislocation trap-site capacity are usually treated numerically.
This work connects the Taylor dislocation density in MSG plasticity directly to the dislocation trap-site density and combines that relation with equilibrium lattice transport and Oriani trapping.
Across the one-way problems, the GND contribution to trap-site density scales as $1/L$ at fixed characteristic strain, where $L$ is the wire radius, beam thickness, or void radius, and combines with problem-specific mean stress to separate site capacity from chemical occupancy.
Size-dependent plasticity thus sets the local hydrogen storage capacity at small scales.

\begin{enumerate}
  \item Torsion isolates trap-density-controlled storage because the mean stress vanishes to the working approximation, so lattice occupancy is uniform and every spatial feature of the trapped field comes from the trap-site density.
    At fixed surface strain, the SSD contribution is size independent, and the uniform GND contribution increases as $1/a$ (with pre-existing traps $\NT^{0}$ leaving the dimensional $1/a$ slope unchanged).
    This suggests a measurable desorption signature of the predicted GND contribution.

  \item Bending activates both occupancy and site-density effects and shows that they are controlled by different mechanical fields.
    Antisymmetric mean stress raises trap occupancy on the tensile side, and the uniform strain gradient increases the number of trap sites on both halves.
    The mechanisms reinforce on the tensile extrados and compete on the intrados, and the GND contribution to trap-site density scales as $1/h$ at fixed surface strain, a result that applies to the outer solution away from the $\mathcal{O}(\leps)$ neutral-axis layer.

  \item Void growth adds spatial localization, producing a near-surface GND trapping layer because, for $N<2/3$, the GND fraction $\rhoG/\rhoS\propto R^{6N-4}$ grows toward the wall.
    At fixed expansion ratio, the local wall GND trap-site density scales as $1/R_0$; the geometric GND trap capacity per unit wall area is independent of $R_0$; and the occupancy-weighted trapped inventory can still vary with $R_0$ through the mean-stress-dependent trap occupancy.
\end{enumerate}

These one-way results establish the storage mechanism and agree quantitatively in the plastic zone with an independent axisymmetric finite-element solver.
The finite-strain cavitation calculation then provides a secondary phenomenological test of this competition under Formulation~C; it does not inherit the analytical $1/L$ trap-site scaling directly.
As the void radius decreases, the strain gradient raises the hydrogen-free cavitation resistance, and the concentrated hydrostatic field raises trap occupancy and strengthens the HELP amplitude reduction.
The resulting softening lowers the MSG strengthening of small voids without removing the size effect across $\xi\in[0.1,0.5]$.

Desorption measurements on wires twisted to fixed surface strain and through-thickness hydrogen measurements in bent foils provide direct tests of the predicted $1/L$ trap-site scalings.
A matched higher-order treatment of the bending neutral-axis layer would extend the present equilibrium outer solutions.
Crack-tip and notch geometries are the natural next applications because large strain gradients and tensile mean stress coexist there.

\section*{Acknowledgements}
The author acknowledges support from the Enlight Foundation Graduate Fellowship via Leland Stanford Junior University.
Support from the Google Antigravity for Science program is gratefully acknowledged.
The author also thanks Prof.~Emilio Mart{\'i}nez-Pa{\~n}eda for a talk at the Stanford Mechanics and Computation Seminar that partially inspired this work.

\section*{Declaration of competing interest}
The author declares that there are no competing interests.

\section*{Data availability}
Analysis scripts and figure sources are available at \mbox{\url{https://github.com/hanfengzhai/HydrogenMSG}}.

\appendix
\crefalias{section}{appendix}
\crefalias{subsection}{subappendix}
\numberwithin{equation}{section}
\counterwithin{figure}{section}
\counterwithin{table}{section}
\renewcommand{\theequation}{\thesection\arabic{equation}}
\renewcommand{\thefigure}{\thesection\arabic{figure}}
\renewcommand{\thetable}{\thesection\arabic{table}}

\section{Higher-order stress and mean-stress derivations}
\label{app:hydrostatic}

The higher-order stress of MSG deformation theory is \cite{gao1999,huang2000}
\begin{equation}
  \tau'_{ijk} = \leps^2 \left[
    \frac{\sige}{\epse}\left(\Lambda_{ijk} - \Pi_{ijk}\right)
    + \frac{\sigY^2 f(\epse) f'(\epse)}{\sige}\,\Pi_{ijk}
  \right],
  \label{eq:app:tau}
\end{equation}
where $\Lambda_{ijk}$ and $\Pi_{ijk}$ are linear in $\eta_{ijk}$ [Eqs.~(21)--(22) of \cite{huang2000}].
The mesoscale cell size is $\leps = \beta (\mu/\sigY) b$ with $\beta \in [1,10]$.

The remainder of this appendix derives the mean stress expressions \cref{eq:bending:sigm,eq:void:sigm,eq:cav:remote}.
The expressions follow from the higher-order equilibrium equation \cref{eq:equilibrium}.
The working mean-stress formulas use the lower-order MSG/CMSG closure $\sigm\approx H$ of \cref{eq:meanstress}.
The $\tau'_{ijk}$ terms proportional to $\leps^2$ are retained once below for reference and then dropped.
That drop is the same constitutive closure, not a derivation of the omitted full contraction $\tau_{jkk,j}$.
The procedure also matches the weak $\leps$ sensitivity reported in \cite{huang2000}.

\subsection{Bending}
\label{app:hydrostatic:bending}

All fields depend on $x_2$ only.
The $k=2$ component of \cref{eq:equilibrium} reads
\begin{equation}
  \frac{\rd s_{22}}{\rd x_2}
  - \frac{\rd^2 \tau'_{222}}{\rd x_2^2}
  + \frac{\rd H}{\rd x_2} = 0
  \quad\Longrightarrow\quad
  H = -s_{22} + \frac{\rd \tau'_{222}}{\rd x_2} + C .
  \label{eq:app:bendingH}
\end{equation}
The surfaces $x_2 = \pm h/2$ are traction-free under the lower-order CMSG closure.
From \cref{eq:app:bendingH}, the generalized normal traction is
$H + s_{22} - \rd\tau'_{222}/\rd x_2 = C$.
Setting that traction to zero on $x_2=\pm h/2$ gives $C=0$.
With $s_{22} = -\sign{x_2}\,\sige/\sqrt{3}$ from \cref{eq:bending:sigdev}, the outer closure $\sigm\approx H$ then reads
\begin{equation}
  \sigm^{\mathrm{out}}(x_2) = \sign{x_2}\,\frac{\sige(x_2)}{\sqrt{3}},
  \qquad
  \lvert x_2\rvert \gg \leps.
\end{equation}
This is \cref{eq:bending:sigm}.
Appendix~A records $\tau'_{ijk}$ but does not determine $\tau_{jkk,j}$, so no $\mathcal{O}[(\leps/h)^{2}]$ remainder is claimed for the omitted full contraction.
The outer field $\sigm^{\mathrm{out}}$ is unused for $\lvert x_2\rvert\lesssim\leps$; a matched inner solution is not constructed (\cref{sec:bending}).

\subsection{Spherical void, small strains}
\label{app:hydrostatic:void}

For the spherically symmetric fields of \cref{sec:void:growth}, the radial component of \cref{eq:equilibrium} is \cite{huang2000}
\begin{equation}
  \frac{\rd H}{\rd R}
  + \frac{\rd s_{RR}}{\rd R}
  + \frac{2}{R}\left(s_{RR} - s_{\theta\theta}\right)
  - \mathcal{T}(R) = 0,
  \label{eq:app:voidequil}
\end{equation}
Here $\mathcal{T}(R)$ collects higher-order stress terms [cf.\ Eq.~(42) of \cite{huang2000}].
Each term is proportional to $\leps^2$ through \cref{eq:app:tau}.
With $s_{RR} = -2s_{\theta\theta} = -\tfrac{2}{3}\sige$, one has $s_{RR} - s_{\theta\theta} = -\sige$.
Integration from the void surface gives
\begin{equation}
  H(R) = H(R_0) - s_{RR}(R) + s_{RR}(R_0)
  + 2\int_{R_0}^{R} \frac{\sige(R')}{R'}\,\rd R' ,
  \label{eq:app:voidintegral}
\end{equation}
up to higher-order stress terms proportional to $\leps^2$ through $\tau'_{ijk}$.
Those $\tau'$ terms are dropped under the working closure $\sigm\approx H$; no order is claimed for the omitted $\tau_{jkk,j}$.
The void surface is traction-free under the same lower-order CMSG closure.
Thus $H(R_0) + s_{RR}(R_0) = 0$, so $H(R_0) = -s_{RR}(R_0) = \tfrac{2}{3}\sige(R_0)$ and
\begin{equation}
  \sigm(R) = H(R)
  = \frac{2}{3}\,\sige(R)
  + 2\int_{R_0}^{R}\frac{\sige(R')}{R'}\,\rd R' ,
\end{equation}
again under the working closure $\sigm\approx H$.
This is \cref{eq:void:sigm}.
Letting $R\to\infty$, where all deviatoric and higher-order stresses vanish, gives the remote stress in \cref{eq:void:sigm}.
Retaining those higher-order terms recovers Eq.~(44) of \cite{huang2000}:
\begin{equation}
  \sigma^{\infty} = 2\int_{R_0}^{\infty}
  \left[\frac{\sige}{R}
  + \frac{\leps^2}{2}\,\frac{R_0^2 u_0}{R^6}
  \left(\frac{2\sige}{\epse}
  + \frac{3\sigY^2 f(\epse) f'(\epse)}{\sige}\right)\right]\rd R .
  \label{eq:app:huang44}
\end{equation}
Evaluating the $\mathcal{O}(\leps^2)$ term in \cref{eq:app:huang44} at $\delta=u_0/R_0=0.2$ with \cref{tab:params} ($l=4.8\,\mu$m, $\varsigma=0.321$) quantifies its exponential effect $\exp(\varsigma\Delta\sigma_{\mathrm{ho}}/\sigY)-1$ on $\cL$.
For $\beta=1$ ($\leps=0.05\,\mu$m), the higher-order stress contribution shifts $\sigma^{\infty}$ by $0.002\%$, $0.042\%$, and $0.171\%$ at $l/R_0=1$, $5$, and $10$ ($\leps/R_0=0.010$, $0.052$, and $0.104$), changing $\cL$ by only $0.005\%$, $0.135\%$, and $0.576\%$ and $\thT$ by even less because $\partial\ln\thT/\partial(\sigm/\sigY)=(1-\thT)\varsigma\le\varsigma$.
For a larger cell-size coefficient $\beta=5$ ($\leps=0.25\,\mu$m), the corresponding $\cL$ shifts remain small at $l/R_0=1$ ($0.128\%$, $\leps/R_0=0.052$) and moderate at $l/R_0=5$ ($3.43\%$, $\leps/R_0=0.26$), reaching $15.4\%$ only at $l/R_0=10$ where $R_0=0.48\,\mu$m approaches $\leps$ ($\leps/R_0=0.52$).

\subsection{Spherical void, finite strains (cavitation)}
\label{app:hydrostatic:cavitation}

In the current configuration the equilibrium equation keeps the structure \cref{eq:app:voidequil}.
The radial coordinate $R$ is replaced by the current radius $r$.
Integration starts at the current void surface $r_0$ [cf.\ Eq.~(62) of \cite{huang2000}].
The same steps give
\begin{equation}
  \sigm(r) = \frac{2}{3}\,\sige(r)
  + 2\int_{r_0}^{r}\frac{\sige(r')}{r'}\,\rd r' ,
  \qquad
  \sigma^{\infty} = 2\int_{r_0}^{\infty}\frac{\sige(r)}{r}\,\rd r ,
\end{equation}
with $\tau'_{ijk}$ terms dropped under the same $\sigm\approx H$ closure.
These are \cref{eq:cav:remote}.
Retaining those higher-order terms recovers Eq.~(63) of \cite{huang2000}.
In the finite-strain setting, $\sige(r)$ uses the logarithmic effective strain and the finite-strain effective gradient \cref{eq:cav:invariants}.
In the hydrogen-softened problem of \cref{sec:void:cavitation}, Formulation~C multiplies the hydrogen-free MSG flow stress by the local factor $1-\xi\thT(r)$ of \cref{eq:cav:softenedflow}, with $l$ held fixed and $\NT$ evaluated from the hydrogen-free Taylor density.

\subsection{Torsion}
\label{app:hydrostatic:torsion}

In torsion the deviatoric stress field \cref{eq:torsion:kinematics,eq:sigdev} is divergence free in the axial direction.
The lateral surface $r=a$ is traction-free under the lower-order CMSG closure.
The radial component of \cref{eq:equilibrium} then forces $H \equiv 0$ [Eq.~(34) of \cite{huang2000}].
The working closure $\sigm\approx H$ then gives $\sigm\approx 0$ as in \cref{eq:torsion:sigm}.

\section{Constitutive flowchart}
\label{app:si:flowchart}

\begin{figure}[htbp]
  \centering
  \includegraphics[width=0.72\textwidth]{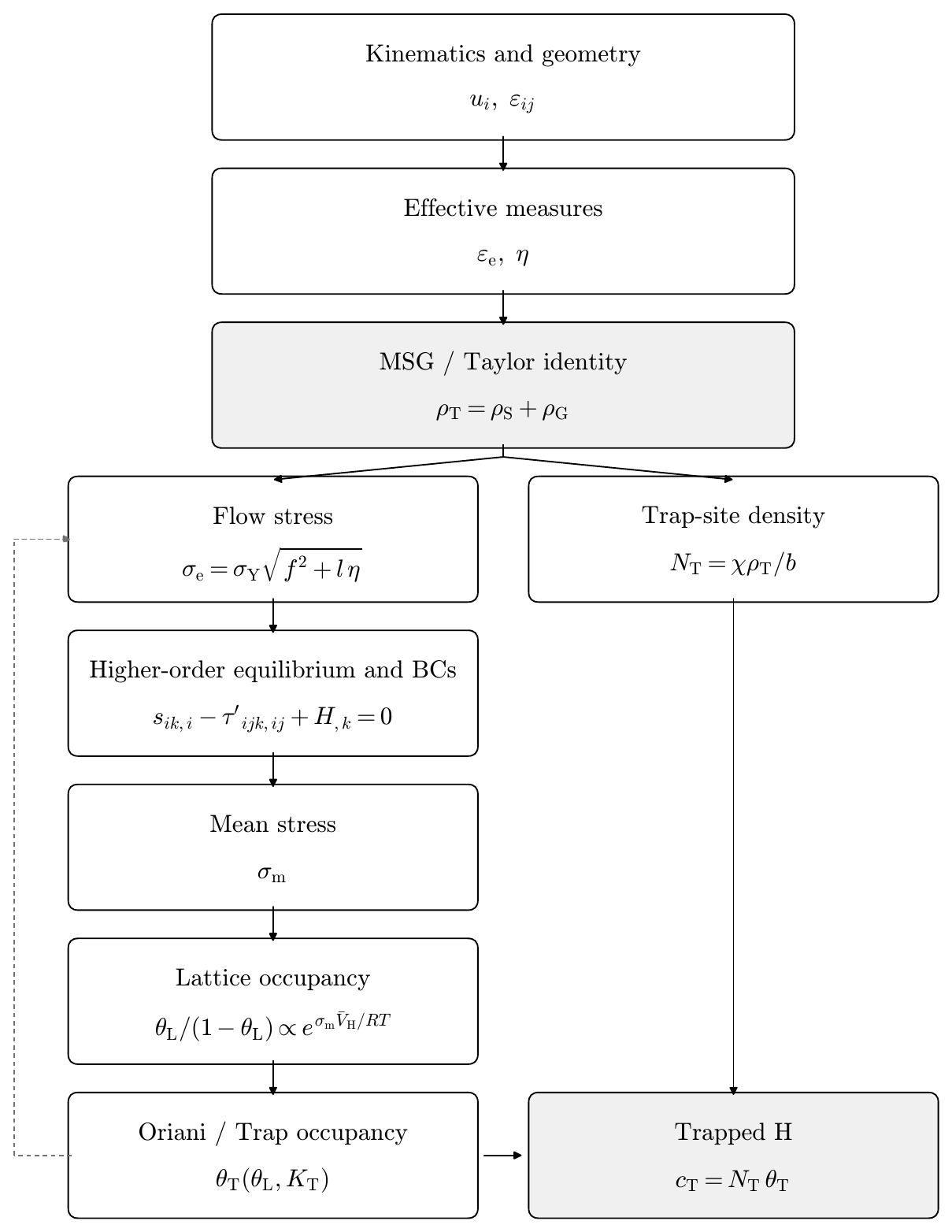}
  \caption{Constitutive MSG--hydrogen chain complementary to \cref{fig:mechanism}.
    Solid arrows: one-way coupling; dashed loop: phenomenological HELP amplitude correction (\cref{sec:cavitation}).}
  \label{fig:overview}
\end{figure}

\Cref{fig:overview} records the constitutive chain that implements the one-way mechanism of \cref{fig:mechanism}: kinematics set $(\epse,\eta)$; the MSG/Taylor relation fixes $\rhoT$ and $\sige$; the constitutive closure sets $\NT$; equilibrium mean stress sets $\thL$; Oriani equilibrium fixes $\thT$; and trapped hydrogen follows as $\cT=\NT\thT$.
The dashed feedback loop is the secondary HELP amplitude correction of \cref{sec:cavitation} and is not part of the one-way analytical contribution.

\section{Axisymmetric void verification and non-hydrostatic demonstration}
\label{app:si}
\label{app:si:void}

This appendix uses an independent two-dimensional axisymmetric finite-element boundary value solver first to verify the hydrostatic spherical-void solution of \cref{sec:void:growth} (\cref{app:si:void:verify}), and second to demonstrate qualitatively that a near-surface GND trapping layer persists under non-hydrostatic remote tension (\cref{app:si:void:nonhyd}).

The finite-element calculation uses a lower-order displacement implementation of the MSG deformation-theory flow stress $\sige=\sigY\sqrt{f^2(\epse)+l\eta}$: the higher-order stress $\tau_{ijk}$ is dropped (the same $\sigm\approx H$ lower-order CMSG closure used in the analytical outer solutions), so the problem is an ordinary displacement BVP.
 The uniaxial response is regularized with the elastic--power-law form of \cref{eq:cav:elasticplastic}, as in the cavitation extension.
Nine-node B-bar axisymmetric elements and secant-modulus iteration solve the mechanical fields; the effective strain gradient $\eta$ is obtained from an $L^{2}$ projection of covariant derivatives of Gauss-point strains without imposing one-dimensional spherical kinematics.
Hydrogen fields are one-way Oriani post-processing of $(\sigm,\NT)$; HELP softening is not active in this appendix.

\subsection{Hydrostatic verification against the semi-analytical void solution}
\label{app:si:void:verify}

\begin{figure}[htbp]
  \centering
  \includegraphics[width=0.44\textwidth]{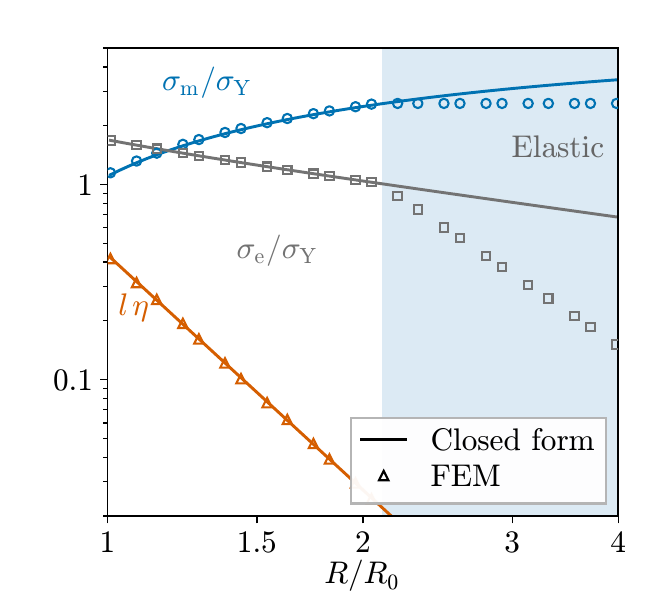}
  \caption{Hydrostatic axisymmetric Q9 B-bar finite-element verification against the semi-analytical spherical-void solution of \cref{sec:void:growth} at $l/R_0=10$ ($\sigma_{zz}^{\infty}/\sigY=\sigma_{rr}^{\infty}/\sigY=2.6$).
    Solid curves: closed-form and quadrature profiles at matching $\delta$; open symbols: finite-element solution; shaded region: outer elastic zone ($R\gtrsim 2.1 R_0$) omitted by the rigid-plastic far-field formula.}
  \label{fig:si:void:verify}
\end{figure}

To benchmark \cref{sec:void:growth} directly, the axisymmetric Q9 sector $R_0\le\rho\le R_{\mathrm{out}}$ with $n_{\rho}=48$, $n_{\theta}=14$, and $R_{\mathrm{out}}/R_0=30$ is loaded by equal remote axial and radial tensions $\sigma_{zz}^{\infty}/\sigY=\sigma_{rr}^{\infty}/\sigY=2.6$ with a traction-free void wall.
\Cref{fig:si:void:verify} compares the finite-element radial profiles of $\sigm/\sigY$, $\sige/\sigY$, and $l\,\eta$ at $l/R_0=10$ against the semi-analytical fields of \cref{eq:void:invariants,eq:void:flowstress,eq:void:sigm} evaluated at the same wall expansion $\delta=u_0/R_0$.

Inside the plastic zone ($R\le 2 R_0$, tested across $l/R_0\in\{0,1,5,10\}$), the two-dimensional finite-element solution agrees with the semi-analytical profiles to within $0.1\%$ in $\epse$ and $\sige$, $1.2\%$ in $l\,\etae$, and $2.5\%$ in $\sigm$ ($<0.9\%$ in both $\cL$ and $\cT$) on the Fig.~\ref{fig:si:void:verify} mesh (with $n_\rho=48$ and $R_{\mathrm{out}}=30 R_0$, peak $\sigm$ error $2.43\%$ at $l/R_0=0$ and $2.42\%$ at $l/R_0=1$), tightening to $1.01\%$ in $l\,\etae$, $2.11\%$ in $\sigm$, and $<0.8\%$ in $\cL,\cT$ on a refined ($n_\rho=60$, $R_{\mathrm{out}}=40 R_0$) grid.
The two solutions separate only in the shaded elastic zone ($R\gtrsim 2.1 R_0$), where the incompressible rigid-plastic formula of \cref{sec:void:growth} omits elastic strains.

\subsection{Non-hydrostatic remote tension}
\label{app:si:void:nonhyd}

\begin{figure}[htbp]
  \centering
  \begin{subfigure}[t]{0.36\textwidth}
    \centering
    \includegraphics[width=\linewidth]{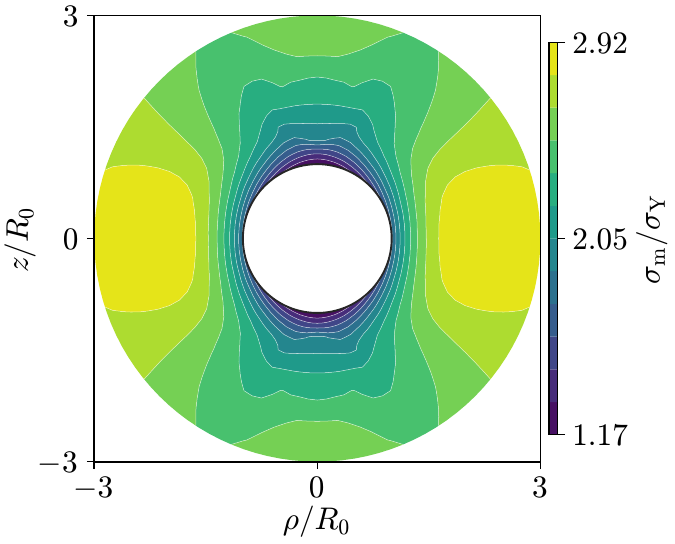}
    \caption{}
    \label{fig:si:void:a}
  \end{subfigure}\hspace{1.2em}
  \begin{subfigure}[t]{0.36\textwidth}
    \centering
    \includegraphics[width=\linewidth]{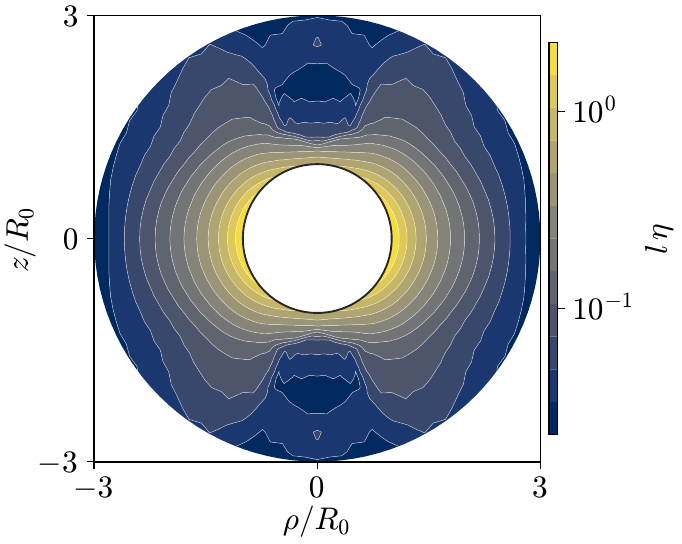}
    \caption{}
    \label{fig:si:void:b}
  \end{subfigure}

  \vspace{0.35em}

  \begin{subfigure}[t]{0.36\textwidth}
    \centering
    \includegraphics[width=\linewidth]{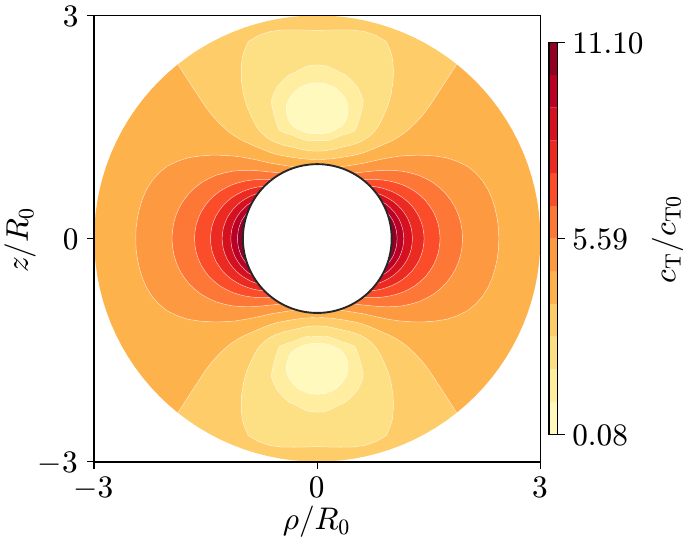}
    \caption{}
    \label{fig:si:void:c}
  \end{subfigure}\hspace{1.2em}
  \begin{subfigure}[t]{0.36\textwidth}
    \centering
    \includegraphics[width=\linewidth]{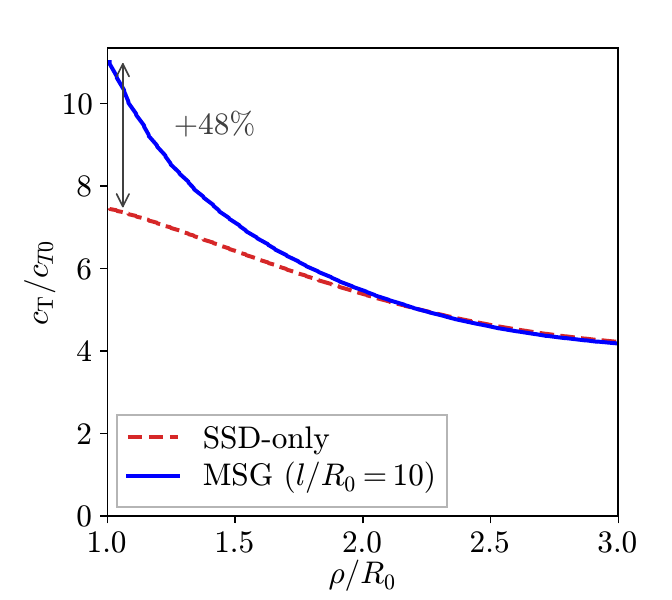}
    \caption{}
    \label{fig:si:void:d}
  \end{subfigure}
  \caption{Qualitative axisymmetric void demonstration at $l/R_0=10$ under non-hydrostatic remote tension ($\sigma_{zz}^{\infty}/\sigY=3.6$, $\sigma_{rr}^{\infty}/\sigY=2.2$).
    (a)~$\sigm$; (b)~$l\,\eta$; (c)~$\cT/c_{T0}$; (d)~equatorial MSG versus SSD-only $\cT$ profiles.
    Qualitative supporting example only; not a validation of \cref{sec:void:growth}.}
  \label{fig:si:void}
\end{figure}

Breaking spherical symmetry tests qualitatively whether the near-surface GND trapping layer survives anisotropic remote loading; because the remote loading and deformation fields now differ from \cref{sec:void:growth}, \cref{fig:si:void} serves strictly as a qualitative demonstration.
Concentrations in \cref{fig:si:void} are normalized by the undeformed conversion scale
\begin{equation}
  c_{T0} = \frac{\chi\,\thT^{0}}{l\,b^{2}},
  \label{eq:si:cT0}
\end{equation}
built from the reservoir occupancy $\thT^{0}$ of \cref{eq:thT0}; within the baseline-free Taylor model, $\NT$ vanishes at zero plastic strain, so $c_{T0}$ is a reference scale, not a literal undeformed concentration.
Equatorial profiles use the cylindrical radial coordinate $\rho/R_0$.

 The same axisymmetric Q9 sector ($n_{\rho}=48$, $n_{\theta}=14$, $R_{\mathrm{out}}/R_0=30$) is solved at $l/R_0=10$ under non-hydrostatic remote traction $\sigma_{zz}^{\infty}/\sigY=3.6$, $\sigma_{rr}^{\infty}/\sigY=2.2$.
The void surface is traction-free, and halving or doubling $n_{\rho}$ leaves the qualitative near-wall elevation of $\eta$ and $\cT$ unchanged.
The displayed contour window extends to about $3R_0$, although the computational boundary is at $30R_0$.
\Cref{fig:si:void} shows near-surface fields and an equatorial MSG versus SSD-only comparison under that loading.

The contours retain a near-wall elevation of the strain gradient and of trapped hydrogen, with additional angular structure from the anisotropic remote traction, in a window out to about $3R_0$.
\Cref{fig:si:void:a} shows that mean stress is not hydrostatically uniform once $\sigma_{zz}^{\infty}\neq\sigma_{rr}^{\infty}$: tensile zones shift $\thL$ and $\thT$ through \cref{eq:oriani}, while \cref{fig:si:void:b} shows that $l\,\eta$ remains concentrated in a shell adjacent to the void surface, the same geometric feature that drives $N_{\mathrm{T}}^{\mathrm{GND}}\propto 1/R_0$ in \cref{fig:void:scale}.
\Cref{fig:si:void:c} translates that mechanical shell into hydrogen: $\cT$ is elevated near the wall because $\NT$ follows the projected strain gradient even though HELP is inactive here.
\Cref{fig:si:void:d} isolates the MSG enhancement relative to the SSD-only (gradient-free) solution under identical non-hydrostatic boundary conditions, plotted versus cylindrical radius $\rho/R_0$.
The MSG profile exceeds the gradient-free reference near the wall, where $\etae$ is largest, and merges toward it in the remote field, where $\etae$ decays.
Because the two constitutive models develop different deformation fields under the same remote tractions, the comparison is qualitative evidence that GND trapping survives broken spherical symmetry, not a pointwise calibration of \cref{eq:void:sigm,eq:void:hydrogen}.

\section{Qualitative mode-I slit demonstration with HELP softening}
\label{app:si:slit}

This appendix reports a plane-strain finite-element demonstration of a sharp center-crack slit under remote tension with the Formulation~C HELP amplitude law of \cref{sec:cavitation} active.
The purpose is qualitative: to show stress, strain, and displacement fields near a slit tip when occupancy-dependent softening couples back into the MSG flow stress.
The calculation is not a fracture-mechanics calibration, nor a claim that continuum HELP governs crack advance.

The spatial discretization follows the same lower-order deformation-theory MSG displacement scheme as \cref{app:si:void}: nine-node B-bar elements, secant-modulus iteration, and an $L^{2}$-projected effective strain gradient $\eta$.
As in \cref{app:si:void}, the uniaxial response uses the elastic--power-law regularization of \cref{eq:cav:elasticplastic}.
The domain is a quarter model of a center crack of half-length $a$, with a traction-free slit face on $y=0$, $0\le x\le a$, ligament constraint $u_y=0$ on $y=0$, $x\ge a$, and symmetry $u_x=0$ on $x=0$.
Remote tension $\sigma_{yy}^{\infty}/\sigY=S$ is applied on the top edge.
Formulation~C softening enters the constitutive loop as $\sige=\sigY(1-\xi\thT)\sqrt{f^{2}(\epse)+l\eta}$ with $\xi=0.3$, identical in structure to the cavitation maps of \cref{sec:cavitation}.
The plotted trapped concentration uses $\cT=\NT\thT$ with the hydrogen-free closure $\NT=\chi\rhoT/b$ and $\rhoT=[f^{2}(\epse)+l\eta]/(l b)$.

\begin{figure}[htbp]
  \centering
  \includegraphics[width=0.62\textwidth]{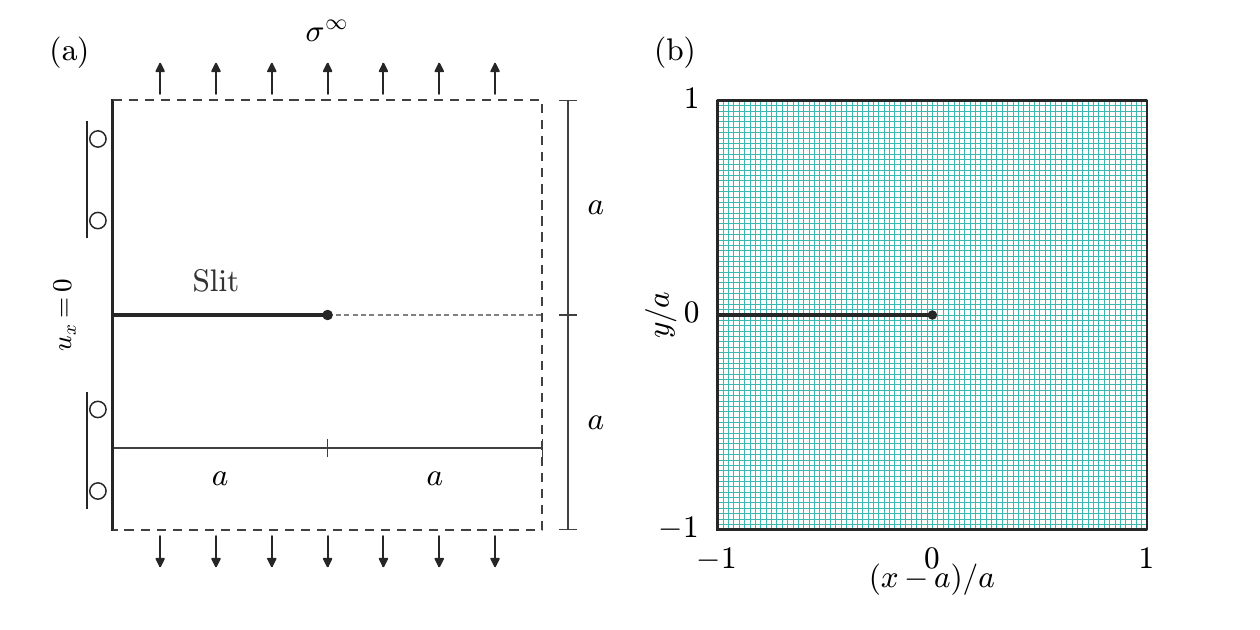}
  \caption{Mode-I slit mesh for the qualitative appendix demonstration (outer box $W/a=H/a=14$).
    (a)~Tip window of side $2a$ under remote tension; (b)~uniform fine tip-window mesh.
    Supporting mesh only; not a fracture-mechanics calibration.}
  \label{fig:si:slit:mesh}
\end{figure}

\begin{figure}[htbp]
  \centering
  \begin{subfigure}[t]{0.36\textwidth}
    \centering
    \includegraphics[width=\linewidth]{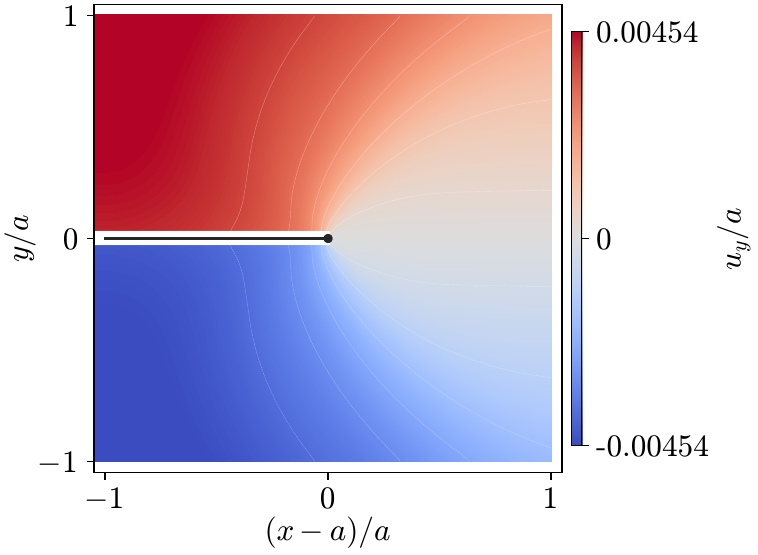}
    \caption{}
    \label{fig:si:slit:a}
  \end{subfigure}\hspace{1.2em}
  \begin{subfigure}[t]{0.36\textwidth}
    \centering
    \includegraphics[width=\linewidth]{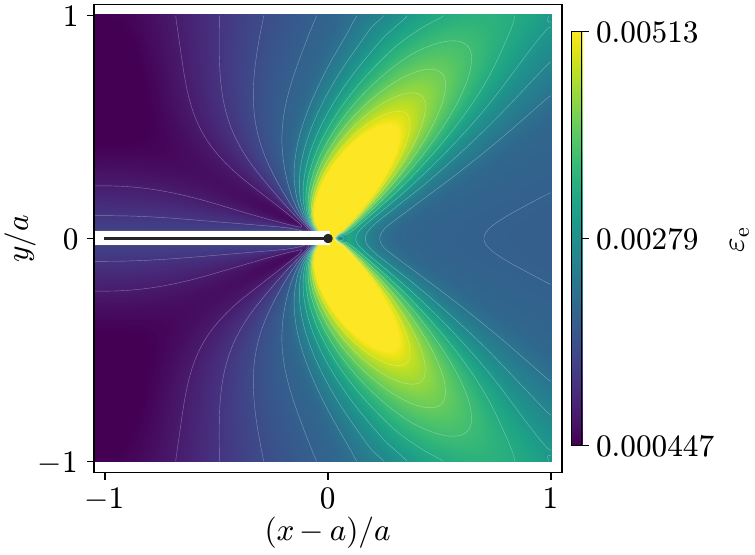}
    \caption{}
    \label{fig:si:slit:b}
  \end{subfigure}

  \vspace{0.35em}

  \begin{subfigure}[t]{0.36\textwidth}
    \centering
    \includegraphics[width=\linewidth]{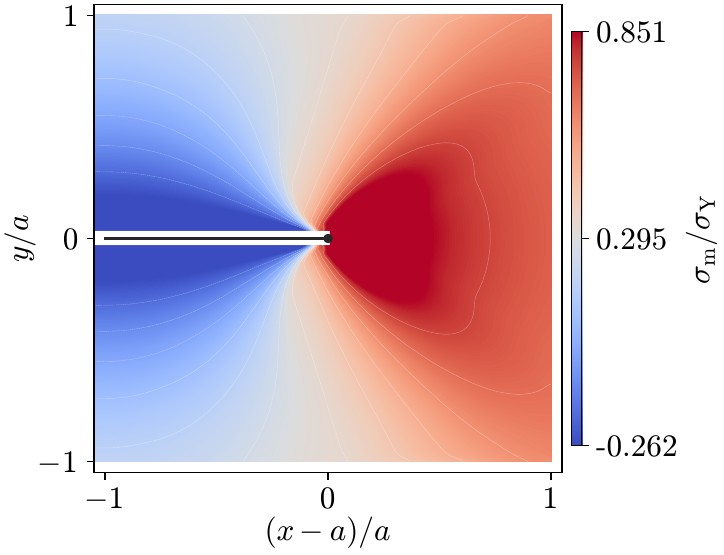}
    \caption{}
    \label{fig:si:slit:c}
  \end{subfigure}\hspace{1.2em}
  \begin{subfigure}[t]{0.36\textwidth}
    \centering
    \includegraphics[width=\linewidth]{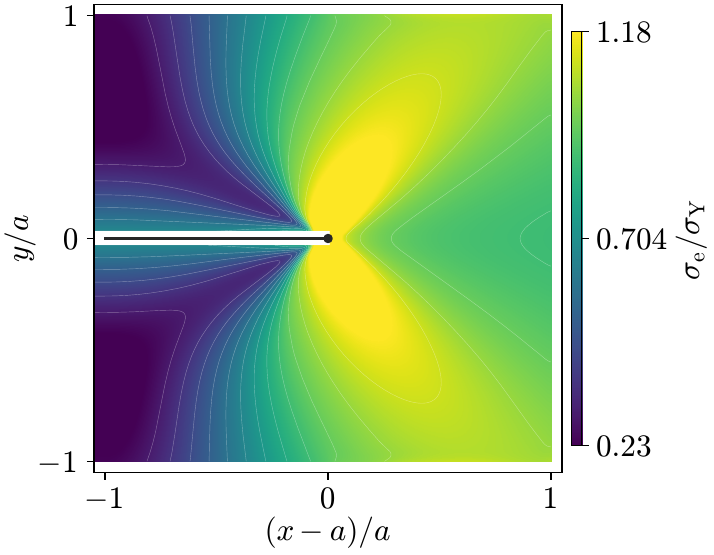}
    \caption{}
    \label{fig:si:slit:d}
  \end{subfigure}

  \vspace{0.35em}

  \begin{subfigure}[t]{0.36\textwidth}
    \centering
    \includegraphics[width=\linewidth]{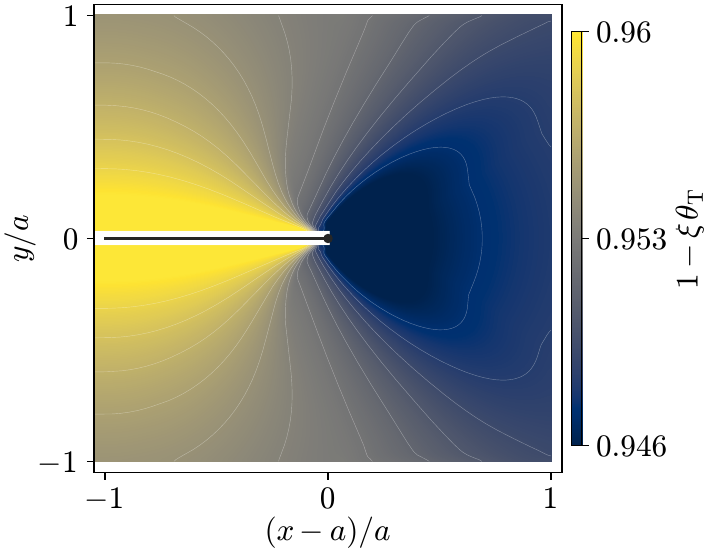}
    \caption{}
    \label{fig:si:slit:e}
  \end{subfigure}\hspace{1.2em}
  \begin{subfigure}[t]{0.36\textwidth}
    \centering
    \includegraphics[width=\linewidth]{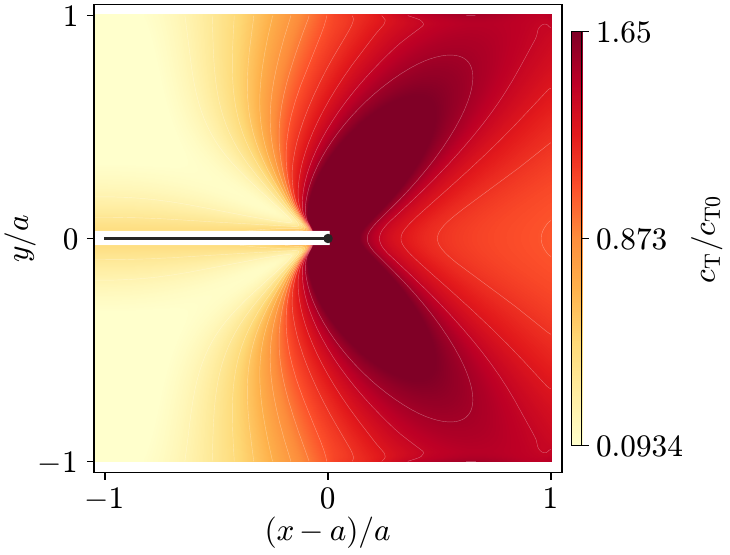}
    \caption{}
    \label{fig:si:slit:f}
  \end{subfigure}
  \caption{Qualitative plane-strain mode-I slit demonstration at $l/a=5$, $\xi=0.3$, $\sigma_{yy}^{\infty}/\sigY=1.0$.
    Tip-window fields of side $2a$: (a)~$u_y/a$; (b)~$\epse$; (c)~$\sigm$; (d)~$\sige$; (e)~$1-\xi\thT$; (f)~$\cT/c_{T0}$.
    Illustrative two-way HELP example only; not a validation of asymptotic crack-tip fields.}
  \label{fig:si:slit}
\end{figure}

A uniform Cartesian Q9 mesh fills the tip-centered window of side $2a$ ($80\times 40$ elements on $|x-a|\le a$, $|y|\le a$, element size $h/a=1/40$), with mild geometric grading (ratio $1.12$) only outside that window to an outer box $W/a=H/a=14$ ($\sim 4.2\times 10^{3}$ elements in total).
The production case is solved at $l/a=5$ and $S=1.0$; the secant iteration converges to a half crack-mouth opening $u_y(0,0^+)/a\simeq 4.24\times 10^{-3}$ (full face-to-face crack-mouth opening $\mathrm{COD}/a=2u_y(0,0^+)/a\simeq 8.48\times 10^{-3}$).
\Cref{fig:si:slit:mesh} shows that tip window: (a)~the local mode-I geometry under remote tension, and (b)~the mirrored uniform Q9 mesh (thick segment: traction-free slit face).
\Cref{fig:si:slit} then shows tip-window contours of opening displacement, effective strain, mean and effective stress, the local softening factor $1-\xi\thT$, and normalized trapped concentration $\cT/c_{T0}$ in the same compact square of side $2a$.

The opening field in \cref{fig:si:slit:a} and the strain concentration in \cref{fig:si:slit:b} show a mode-I tip process zone under the applied remote tension (half crack-mouth opening $u_y(0,0^+)/a$$\simeq 4.24\times 10^{-3}$ on the production mesh).
Mean and effective stresses (\cref{fig:si:slit:c,fig:si:slit:d}) rise ahead of the tip; the effective-stress panel includes the HELP knockdown.
The HELP factor $1-\xi\thT$ in \cref{fig:si:slit:e} is reduced most strongly on the ligament ahead of the tip, where mean-stress-driven trap occupancy is elevated, while the crack-face wake remains comparatively less softened.
\Cref{fig:si:slit:f} shows the corresponding trapped-hydrogen field as a pair of off-axis lobes ahead of the tip, not a single on-axis maximum, reflecting the competition between the MSG tip gradient (which elevates $\NT$) and the mean-stress drift in Oriani equilibrium.

A nested uniform tip-window hierarchy with the same outer box (M1--M4; production mesh M3 $=80\times 40$) leaves the qualitative tip-window patterns of \cref{fig:si:slit} unchanged from M2 through M4; the demonstration is not a quantitative mesh-convergence study.

\clearpage
\section*{Declaration of generative AI and AI-assisted technologies in the writing process}
During the preparation of this work the author used ChatGPT~5.6 to assist with writing and polishing the manuscript.
The author also used frontier models (i.e., Fable, Astra, and Carbon) to cross-check the accuracy of the derivations.
After using these tools, the author reviewed and edited the content as needed and takes full responsibility for the content of the published article.

\bibliographystyle{abbrvnat}
\bibliography{references}

\end{document}